\documentclass[times, twocolumn, authoryear]{aastex631}
\usepackage{CJK}
\usepackage{graphicx}
\usepackage{enumerate}
\usepackage{amssymb, amsmath}
\usepackage{color}
\usepackage{ulem}
\usepackage{appendix}
\usepackage{comment}
\usepackage{natbib}
\usepackage{booktabs}

\usepackage[nodayofweek]{datetime}
\newdateformat{monthyearday}{%
  \THEYEAR\ \monthname[\THEMONTH] \twodigit{\THEDAY}}
  
\accepted{December 30, 2026}
\submitjournal{AJ}
\shorttitle{Subaru/VAMPIRES H$\alpha$ observations of the AB~Aur system}
\shortauthors{Uyama et al.}

\begin{document}

\title{Simultaneous H$\alpha$ Polarimetric and Spectral Differential Imaging of
AB~Aur: A Localized H$\alpha$ Excess at $f_1$ and the Optical Variation of AB~Aur~b}

\correspondingauthor{Taichi Uyama}
\email{taichi.uyama.astro@gmail.com}

\author[0000-0002-6879-3030]{Taichi Uyama}
    \affiliation{Astrobiology Center, 2-21-1 Osawa, Mitaka, Tokyo 181-8588, Japan}
    \affiliation{National Astronomical Observatory of Japan, 2-21-1 Osawa, Mitaka, Tokyo 181-8588, Japan}

\author[0000-0001-6341-310X]{Miles Lucas}
    \affiliation{Steward Observatory, University of Arizona, Tucson, AZ 85721, USA}
    \affiliation{Subaru Telescope, National Astronomical Observatory of Japan, 650 N. Aohoku Pl., Hilo, HI 96720, USA}

\author[0000-0002-3053-3575]{Jun Hashimoto}
    \affiliation{Academia Sinica Institute of Astronomy \& Astrophysics (ASIAA), 11F of Astronomy-Mathematics Building, AS/NTU, No.1, Sec. 4, Roosevelt Road, Taipei 106319, Republic of China}
    \affiliation{Astrobiology Center, 2-21-1 Osawa, Mitaka, Tokyo 181-8588, Japan}

\author[0000-0002-0675-276X]{Ya-Wen Tang}
    \affiliation{Academia Sinica Institute of Astronomy \& Astrophysics (ASIAA), 11F of Astronomy-Mathematics Building, AS/NTU, No.1, Sec. 4, Roosevelt Road, Taipei 106319, Republic of China}

\author[0000-0003-0568-9225]{Yuuhiko Aoyama}
    \affiliation{School of Physics and Astronomy, Sun Yat-sen University, Zhuhai 519082, People's Republic of China}

\author[0000-0002-7405-3119]{Thayne Currie}
    \affiliation{Department of Physics and Astronomy, University of Texas-San Antonio, 1 UTSA Circle, San Antonio, TX 78249, USA}
    \affiliation{Subaru Telescope, National Astronomical Observatory of Japan, 650 N. Aohoku Pl., Hilo, HI 96720, USA}
    
\author[0000-0001-9290-7846]{Ruobing Dong}
    \affiliation{Kavli Institute for Astronomy and Astrophysics, Peking University, Beijing 100871, People’s Republic of China}
    \affiliation{Department of Physics and Astronomy, University of Victoria, Victoria, BC, V8P 5C2, Canada}
    
\author[0000-0002-1097-9908]{Olivier Guyon}
    \affiliation{Steward Observatory, University of Arizona, Tucson, AZ 85721, USA}
    \affiliation{Subaru Telescope, National Astronomical Observatory of Japan, 650 N. Aohoku Pl., Hilo, HI 96720, USA}
    \affiliation{Astrobiology Center, 2-21-1 Osawa, Mitaka, Tokyo 181-8588, Japan}
    
\author[0000-0002-6964-8732]{Kellen Lawson}
    \affiliation{Center for Space Sciences and Technology, University of Maryland, Baltimore County, 1000 Hilltop Circle, Baltimore, MD 21250, USA}
    \affiliation{Astrophysics Science Division, NASA-GSFC, 8800 Greenbelt Road, Greenbelt, MD 20771, USA}
    \affiliation{Center for Research and Exploration in Space Science and Technology, NASA-GSFC, 8800 Greenbelt Road, Greenbelt, MD 20771, USA}
    
\author[0000-0002-3047-1845]{Julien Lozi}
    \affiliation{Subaru Telescope, National Astronomical Observatory of Japan, 650 N. Aohoku Pl., Hilo, HI 96720, USA}
    
\author[0000-0001-6205-9233]{Maxwell Millar-Blanchaer}
    \affiliation{Department of Physics, University of California, Santa Barbara, CA, 93106, USA}
    
\author[0000-0002-8352-7515]{Barnaby Norris}
    \affiliation{Sydney Institute for Astronomy, School of Physics, Physics Road, University of Sydney, NSW 2006, Australia}
    \affiliation{Sydney Astrophotonic Instrumentation Laboratories, Physics Road, University of Sydney, NSW 2006, Australia}
    \affiliation{AAO-USyd, School of Physics, University of Sydney, NSW 2006, Australia}
    
\author[0000-0002-6510-0681]{Motohide Tamura}
    \affiliation{Astrobiology Center, 2-21-1 Osawa, Mitaka, Tokyo 181-8588, Japan}
    
\author[0000-0001-7026-6291]{Peter Tuthill}
    \affiliation{Sydney Institute for Astronomy, School of Physics, Physics Road, University of Sydney, NSW 2006, Australia}
    
\author[0000-0003-3567-6839]{Manxuan Zhang}
    \affiliation{Department of Physics, University of California, Santa Barbara, CA, 93106, USA}

\author[0000-0002-1094-852X]{Kyohoon Ahn}
    \affiliation{Subaru Telescope, National Astronomical Observatory of Japan, 650 N. Aohoku Pl., Hilo, HI 96720, USA}
    \affiliation{Korea Astronomy and Space Science Institute Daedeokdae-ro 776, Yuseong-gu Daejeon 34055, Republic of Korea}
\author[0000-0001-6305-7272]{Jeffrey Chilcote}
    \affiliation{Department of Physics and Astronomy, University of Notre Dame, 225 Nieuwland Science Hall,
Notre Dame, IN 46556 USA}
\author[0000-0003-4514-7906]{Vincent Deo}
    \affiliation{Optical Sharpeners, Manosque, France}
    \affiliation{Subaru Telescope, National Astronomical Observatory of Japan, 650 N. Aohoku Pl., Hilo, HI 96720, USA}
\author[0000-0001-5978-3247]{Tyler Groff}
    \affiliation{NASA Goddard Space Flight Center, Greenbelt, MD 20771}
\author[0000-0001-5213-6207]{Nemanja Jovanovic}
    \affiliation{California Institute of Technology, 1200 E California Blvd, Pasadena, CA 91125, USA}
\author[0000-0001-6258-2673]{Sandrine Juillard}
    \affiliation{Subaru Telescope, National Astronomical Observatory of Japan, 650 N. Aohoku Pl., Hilo, HI 96720, USA}
    \affiliation{Steward Observatory, University of Arizona, 933 N. Cherry Avenue, Tucson, AZ 85721, USA}
\author{Yoshito Ono}
    \affiliation{Subaru Telescope, National Astronomical Observatory of Japan, 650 N. Aohoku Pl., Hilo, HI 96720, USA}
\author[0000-0001-8224-9106]{Garima Singh}
    \affiliation{Subaru Telescope, National Astronomical Observatory of Japan, 650 N. Aohoku Pl., Hilo, HI 96720, USA}
\author[0000-0002-9372-5056]{Nour Skaf}
    \affiliation{Institute for Astronomy, University of Hawaii, Hilo, HI 96720, USA}
\author[0000-0003-4018-2569]{Sébastien Vievard}
    \affiliation{Subaru Telescope, National Astronomical Observatory of Japan, 650 N. Aohoku Pl., Hilo, HI 96720, USA}
    \affiliation{Space Science and Engineering Initiative, College of Engineering, University of Hawai‘i, Hilo, HI 96720, USA}
    \affiliation{Institute for Astronomy, University of Hawaii, Hilo, HI 96720, USA}

\begin{abstract}
AB~Aur hosts a complex protoplanetary disk and an enigmatic signal widely identified as a protoplanet (AB~Aur~b).  We present 2024 Subaru/SCExAO+VAMPIRES imaging with simultaneous narrowband H$\alpha$ and adjacent-continuum (H$\alpha$\_cont) filters, which allows polarimetric and spectral differential imaging (PDI and SDI) on the same data set, with simultaneous SCExAO/CHARIS near-infrared imaging, and re-reduced 2021 VLT/SPHERE/ZIMPOL H$\alpha$/continuum data. VAMPIRES detected AB~Aur~b in total intensity in both filters, with no large change in shape and a polarization below $24\%$. CHARIS also detected it, whereas ZIMPOL did not. Since 2020 its optical flux has varied more than the star's, while its near-infrared brightness remained similar, suggesting they trace different components. Like the HST H$\alpha$ variability, this is a potential signature of variable accretion. These results and earlier near-infrared and H$\alpha$ observations are consistent with an accreting object embedded in circumplanetary material. In H$\alpha$ polarized intensity the $S_2$ spiral, the bridge and the $f_1$ arm are detected. The $f_1$ arm follows a logarithmic spiral of sky pitch angle $67^\circ \pm 6^\circ$ out to an inflection node at $29 \pm 2$\,au, beyond which it flattens to $39^\circ \pm 4^\circ$. After SDI, only $f_1$ retains a likely H$\alpha$ excess, which coincides with the brightest polarized emission at its radius in both filters and can arise from a local density or illumination enhancement scattering the stellar H$\alpha$ line or from in-situ H$\alpha$. The suppression of $S_2$ and the bridge and the stable stellar line-to-continuum ratio suggest that the excess is local to $f_1$ and may include an in-situ component.
\end{abstract}

\section{Introduction} \label{sec: Introduction}

Giant planets form within the first few million years of a protoplanetary disk's life, and the disks that host them are rarely smooth. High-contrast imaging and (sub)millimeter interferometry have detected rings, gaps, cavities, spiral arms, and velocity kinks. Such substructures are widely interpreted as signposts of embedded companions. Spiral arms carry additional information, since a perturber launches density waves at its Lindblad resonances that wind into arms and approximately corotate with it \citep[e.g.,][]{Goldreich1979, Dong2015}. Their morphology and pattern speed can be compared with a candidate orbit. A single perturber can launch several arms \citep[e.g.,][]{Bae2018a}, and recovering a driver from morphology alone is not straightforward \citep[e.g.,][]{Stevenson2024}. Detecting the planet itself is the more direct test, and the confirmed cases are associated with cleared regions of their disks, two within the cavity of the PDS~70 protoplanetary disk \citep{Keppler2018, Haffert2019} and two in the gapped WISPIT~2 disk \citep{Close2025wispit, Lawlor2026}.

The Herbig~Ae/Be star AB~Aur \citep[$2.4\,M_\odot$;][]{Currie2022}, located at a distance of $d = 157.9 \pm 0.4$\,pc \citep[from the Gaia DR4 parallax corrected for the tentative parallax bias;][]{2026arXiv261203167H}, hosts one of the most structured protoplanetary disks accessible to direct imaging. Near-infrared (NIR) observations resolved a system of spiral arms extending over several hundred au \citep[e.g.,][]{Hashimoto2011, Boccaletti2020}, and millimeter interferometry showed a large dust cavity together with gas that continues inside it \citep[e.g.,][]{Tang2012, Tang2017}.

The AB~Aur disk also hosts a concentrated emission source at $r$ $\approx$ 0\farcs{}6 \citep{Currie2022}.  This source -- AB~Aur~b -- was imaged from ground-based extreme adaptive optics (AO) using the Subaru Coronagraphic Extreme Adaptive Optics (SCExAO) system \citep{Jovanovic2015} coupled to the Coronagraphic High Angular Resolution Imaging Spectrograph \citep[CHARIS;][]{Groff2016} at 1.1--2.4\,$\mu$m and the Visible Aperture Masking Polarimetric Imager for Resolved Exoplanetary Structures \citep[VAMPIRES;][]{Norris2015} at H$\alpha$.    Separately, the Hubble Space Telescope (HST) revealed its detection in optical and NIR photometry \citep{Currie2022}.  Its properties -- weak NIR polarization signal, astrometry consistent with orbital motion, NIR spectrum (different than that expected for scattered starlight), H$\alpha$ detection (consistent with accretion), and location coincident with that expected for a spiral-driving planet -- provide evidence that it is a site of active planet formation and may be a direct detection of an embedded protoplanet.

The history of follow-up studies for AB~Aur~b has been complex, suggesting that AB~Aur~b may be a temporally variable object with multiple emission sources.  HST photometry across the Balmer discontinuity was read as evidence for scattered starlight and not for intrinsic emission \citep{Zhou2023}, while \citet{Currie2025} argued that this photometry was biased by an oversubtraction of the disk background. Keck/NIRC2 narrowband imaging did not detect Pa$\beta$ (1.28\,$\mu$m) emission at the position of AB~Aur~b \citep{Biddle2024}, whereas \citet{Currie2024} reported a CHARIS detection at wavelengths covering Pa$\beta$ and attributed the difference to image quality and the adopted source model.  
Multi-epoch F656N monitoring detected AB~Aur~b but found the companion to vary by a factor of $\sim 4$ without following the stellar light curve, so that starlight scattered without obstruction from the star cannot be the only source of its emission \citep{Bowler2025}. Integral-field spectroscopy detected AB~Aur~b in H$\alpha$ in three separate data sets, revealing it to have a velocity-dependent H$\alpha$ signal that differs from the average disk spectrum \citep{Currie2025} and resembles an inverse P~Cygni profile suggesting accretion.
Broadly speaking, the cases for scattered light and for intrinsic emission both rest on observables that respond to more than one process, so neither case by itself separates accretion from scattering.

Closer to the star, the disk shows signs of further perturbers. Observations of CO with the Atacama Large Millimeter/submillimeter Array (ALMA) revealed two trailing spirals inside the dust cavity. \citet{Tang2017} attributed them to an unseen companion at $60$--$80$\,au and suggested an additional companion at $r \approx 30$\,au, where the CO brightness peaks and the spiral pitch angle is large. At a similar separation one of the inner NIR spirals shows a twist, which \citet{Boccaletti2020} reproduced with a planet-driven density wave.
Spiral arms can also arise from gravitational instability, whose kinematic signatures ALMA has detected in the outer disk of AB~Aur \citep{Speedie2024}. Late infall onto the outer disk \citep{Speedie2025} can produce similar kinematic signatures \citep{Calcino2026}, and these outer arms differ in scale, and likely in origin, from the inner spirals within $\sim 60$\,au studied here \citep[e.g.,][]{Tang2017, Boccaletti2020}. The motion of the arms can distinguish these origins. In MWC~758, for example, the pattern speed of the arms constrained the orbital radius of a putative driving planet on a circular orbit \citep{Ren2018, Ren2020} and was inconsistent with gravitational instability \citep{Ren2020}. In AB~Aur, multi-epoch NIR polarimetry has tracked the rotation of individual features and found the disk to depart from Keplerian motion inside $\sim 60$\,au \citep{Boccaletti2026}. The measured rotation of the spiral $S_1$, in the nomenclature of \citet{Boccaletti2020, Boccaletti2026}, is too slow for a perturber on a circular orbit at $f_1$, the feature at its inner root, while the rotation of $S_2$ does not exclude a dynamical link with AB~Aur~b. Interactions with several protoplanets on eccentric orbits inclined to the disk may underlie the non-Keplerian motion \citep{Boccaletti2026}, but the complexity of the system leaves the number and orbits of the perturbers undetermined.

For AB~Aur~b and for the disk features near the star alike, separating line emission from scattered light requires observables with different sensitivities to the two, recorded at the same epoch. H$\alpha$ excess over an adjacent continuum tracks line emission once the scattered stellar spectrum cancels, while linear polarization tracks single scattering off dust. 
SCExAO/VAMPIRES can measure the H$\alpha$ excess and the linear polarization in the same data set, recording the matched narrowband pair simultaneously with synchronized polarization modulation \citep{Lucas2024}.

We present VAMPIRES H$\alpha$ and continuum imaging of AB~Aur obtained on 2024 November~22, reduced in polarimetric, angular and spectral differential modes, together with simultaneous NIR data from CHARIS \citep{Groff2016} as well as a re-reduction of the archival H$\alpha$ data taken on 2021 October~30 \citep{Boccaletti2026} with the Very Large Telescope (VLT) / Spectro-Polarimetric High-contrast Exoplanet REsearch Zurich Imaging Polarimeter \citep[SPHERE/ZIMPOL;][]{Schmid2018}.
Sections~\ref{sec:subaru} and~\ref{sec:zimpol} describe the two data sets and their reduction, and Section~\ref{sec:discussion} discusses AB~Aur~b, the H$\alpha$ to continuum behavior of the disk surface, and the morphology of the inner spirals in polarized light. 

\section{Subaru/SCExAO data} \label{sec:subaru}
\subsection{Observations}
\label{sec:scexao obs}

We observed AB~Aur on 2024 November~22 UT with Subaru/SCExAO+VAMPIRES and the Adaptive Optics 3000 \citep[AO3k;][]{Lozi2022} system. 
The data were taken in the H$\alpha$ spectral differential imaging (SDI) mode through the narrowband H$\alpha$ ($\lambda_{\mathrm c}\simeq656.3$~nm, $\Delta\lambda\simeq1.0$~nm) and the adjacent continuum (hereafter H$\alpha$\_cont, $\lambda_{\mathrm c}\simeq647.7$~nm, $\Delta\lambda\simeq2.0$~nm) filters \citep{Uyama2020}, combined with the polarimetric differential imaging (PDI) mode with synchronized half-wave plate (HWP) rotation, at a detector plate scale of $5.9~\mathrm{mas\,pix^{-1}}$ \citep{Lucas2024}. The sequence was taken in pupil-tracking mode for angular differential imaging \citep[ADI;][]{Marois2006}.

The total exposure time is $6.67\times10^{3}$~seconds ($1.85$~h) in each channel. Over the on-source time, the field rotated by $71\fdg9$. The two narrowband filters were exchanged between the two cameras during the sequence. Each channel is assembled from both cameras in nearly equal proportion. The PDI reduction uses the 35 complete 16-state polarimetric cycles ($1.84$~h in each channel).

We also observed three standard stars.

\begin{itemize}
    \item Unpolarized Standard HD~49736 (F8V, $V=6.94$), with 3 complete 16-state cycles ($566$\,s in each channel), providing high-precision constraints on the upstream telescope and instrument polarization. The star is not a cataloged polarization standard, but its measured polarization, $p = 8 \pm 8$\,ppm \citep{Piirola2020}, is consistent with negligible polarization, so we adopted it as the unpolarized reference.
    \item Polarized Standard HD~43384 (B3Iab, $V=6.25$), with 2 complete 16-state cycles ($378$\,s in each channel), used to calibrate the polarimetric efficiency and position angle offset relative to catalog values ($p_{\mathrm{cat}} = 2.86\%$ and $\theta_{\mathrm{cat}} = 170\fdg0$, \citealt{Heiles2000}).
    \item Photometric Flux Standard (see Section~\ref{sec:photcal}) HD~31233 (K0V, $V=7.21$), with a total exposure of $401$\,s in each channel, used to derive absolute spectrophotometric flux conversion factors.
\end{itemize}

We simultaneously used CHARIS in the low-resolution broadband mode ($1.16$--$2.37\,\mu$m, $\mathcal R\sim18$, and a pixel scale of $16.1~\mathrm{mas\,pix^{-1}}$) \citep{Currie2026} with the Lyot coronagraph (113-mas inner working angle) and the satellite-spot astrogrids. The astrogrids were generated at the AO modules and also appear in the VAMPIRES data, although no coronagraph was used for VAMPIRES.
The AB~Aur science sequence contains $291$ extracted data cubes, with an exposure time of $\approx30.98$~s per cube, corresponding to a total integration time of $9.02\times10^{3}$~seconds ($2.50$~hours) and a parallactic-angle rotation of $72\fdg2$.

\subsection{VAMPIRES Data Reduction}
\label{sec:reduction}

\subsubsection{Pre-processing}
\label{sec:preproc with VAMPIRES DPP}

We calibrated and combined the raw frames with the VAMPIRES Data Processing Pipeline \citep[VAMPIRES DPP\footnote{\url{https://github.com/scexao-org/vampires_dpp}};][]{Lucas2024}. From each frame we subtracted the average of the $82$ background files ($80$ sky and $2$ dark) taken with the same exposure time by the same camera, which contains the bias, the dark current and the sky, instead of the single file closest in time that the pipeline uses by default. We then registered the frames by discrete-Fourier-transform (DFT) cross-correlation, cropped them to a common field, and applied the same DFT recentering before combination, so that the stellar image is centered to subpixel accuracy in every combined image. By default the pipeline combines the $\approx59$ exposures of $0.2$~s of each polarimetric state with a median. At the separation of AB~Aur~b only $\approx0.1$ photoelectrons per pixel are recorded in one exposure, so most exposures record none in a given pixel and the median suppresses the signal of a faint source. We therefore adopted a mean. For AB~Aur we also converted each exposure to numbers of photoelectrons before taking the mean (photon counting), and we corrected all contrasts and flux densities for the light that the detectors do not record at such low levels (Appendix~\ref{sec:lowlight_appendix}). The bright, unsaturated stellar core is preserved in every frame because the observations are non-coronagraphic, and the core serves both as the astrometric reference and as the empirical instrumental point-spread function (PSF). The pipeline produced, for each filter, a registered pre-ADI cube together with the corresponding parallactic-angle data used for derotation. We recomputed these angles with the target coordinates precessed to the date of the observation, which the pipeline does not do (a change of $0\fdg1$--$1\fdg7$). For the polarimetric sequences, the VAMPIRES DPP similarly performed master calibration and subpixel stellar centering for each HWP state, outputting calibrated pre-processed files that served as the inputs for the PDI post-processing (Section~\ref{sec:pdi_reduction}).

\subsubsection{Absolute Flux Calibration}
\label{sec:photcal}

The default VAMPIRES DPP flux calibration, which scales a photospheric template to a fixed catalog magnitude, is unreliable for AB~Aur, because the H$\alpha$ count rate is contaminated by the stellar H$\alpha$ emission line and the continuum brightness of this variable star at the epoch of observation is not captured by a static template.  We therefore anchored the absolute scale to the standard star HD~31233, reduced identically and observed on the same night, and transferred its conversion factors, derived for each camera and filter, to AB~Aur with a small differential airmass-extinction correction (Appendix~\ref{sec:photcal_appendix}). The transfer yields in-band flux densities of $F_{\star,\mathrm{H\alpha}}=6.05$~Jy and $F_{\star,\mathrm{cont}}=3.50$~Jy, including the correction for the detector response. The associated systematic uncertainties of the absolute flux scale are $\sim$6.8\% and $\sim$13.5\%. The H$\alpha$ value is the mean of the two cameras, which differ by $\pm19\%$ (Appendix~\ref{sec:apply}). These uncertainties cancel in every contrast and enter only where a flux is given in Jy.

\subsubsection{ADI/SDI Post-processing}
\label{sec:klip}

Before PSF subtraction we applied an additional frame selection to reject exposures taken under poor AO correction.  We used the stellar central pixel value in the H$\alpha$ channel as an image-quality metric and retained frames above its $40$th percentile. 
We applied the same frame selection to the H$\alpha$\_cont data to preserve their frame-by-frame correspondence.
After the exclusion of six images that combine fewer than $50$ exposures, the selection retained $338/573$ pre-ADI images ($59\%$), corresponding to an effective integration time of $4.0\times10^{3}$~seconds and a field rotation of $\simeq70^{\circ}$ in each channel. As a mean does not reject cosmic rays, we replaced pixels at $r > 45$~pix that exceed the temporal median of the images from the same camera by more than $10\sigma$ with that median. We took the empirical PSF of each filter to be the median of its frame-selected, registered images in the detector frame before derotation, so that the PSF retains the diffraction pattern of the telescope spiders, which is fixed in this frame in pupil-tracking mode. A Moffat fit gives full widths at half maximum (FWHM) of $20.2$~mas (H$\alpha$) and $18.5$~mas (H$\alpha$\_cont), close to the diffraction limit at these wavelengths.

VAMPIRES enables double SDI \citep{Smith1987,Uyama2020} by switching the filters connected to the two cameras, but we combined the two camera channels into calibrated H$\alpha$ and H$\alpha$\_cont pre-ADI cubes. This choice preserves the photometry and morphology in each band. A double-SDI reduction would be optimal for searching for a purely line-emitting source whose continuum flux is negligible \citep[e.g., H$\alpha$ jet;][]{Uyama2022}, but the disk and companion of AB~Aur were detected in both the H$\alpha$ and H$\alpha$\_cont channels \citep{Currie2022}.

The total exposure time for the reference star HD~31233 is too short to use as a PSF reference for reference-star differential imaging, and we used ADI to subtract starlight and speckles.
We modeled and subtracted a reference PSF from the frame-selected pre-ADI cubes with the Karhunen--Lo\`eve Image Projection (KLIP) algorithm \citep{Soummer2012} as implemented in \texttt{pyKLIP} \citep{pyklip}. 
We performed ADI post-processing over a single annulus and subsection with a minimum rotation gap of $3^{\circ}$ between the science frame and its references. The KL modes were computed from the $200$ reference frames most correlated with each science frame, and no high-pass filter was applied. The annulus extends from $2$~pix ($0\farcs012$) to the edge of the valid field at $\approx 370$~pix ($2\farcs2$). We reduced the two channels with the same frames and KLIP parameters, because ADI self-subtraction depends on both. Appendix~\ref{sec:coadd_comparison} compares the post-ADI images for different methods of combining the exposures.

To isolate the H$\alpha$ line emission from the underlying continuum, we performed SDI on the ADI-processed images. 
We scaled the post-ADI H$\alpha$\_cont image by the ratio of the stellar fluxes in the two channels, measured by aperture photometry of the empirical PSFs within $170$~pix (Section~\ref{sec:contrast_extended}), and then subtracted it from the post-ADI H$\alpha$ image. The surface brightness of a resolved feature scales with the total stellar flux, whereas the ratio of the PSF peaks is $13\%$ lower because the H$\alpha$ PSF is broader.
ADI removes most of the stellar diffraction pattern, so the post-ADI images are dominated by circumstellar features whose angular scale does not depend on wavelength. A radial rescaling by the wavelength ratio of $1.013$, as in classical speckle-suppression SDI ($r_{\mathrm{speckle}}\propto\lambda$), would displace these features by $0.3$--$0.4$~pix at the radius of $f_1$.
We therefore applied only the scalar count scaling, so that $I_{\mathrm{SDI}}$ is a purely spectral (line-minus-continuum) subtraction that preserves the spatial scale of any extended H$\alpha$ emission. Aperture sums are linear, so photometry on $I_{\mathrm{SDI}}$ equals the difference of the photometry on the two post-ADI images for the same aperture and scaling.

\subsubsection{PDI Post-processing}
\label{sec:pdi_reduction}

We reduced the polarimetric data with the polarimetry module of the VAMPIRES DPP \citep{Lucas2024}. As the double-difference demodulation requires all 16 modulation states (4 HWP angles $\times$ 2 ferroelectric liquid crystal states $\times$ 2 camera channels), we retained all 35 complete polarimetric cycles without frame selection. The cycles were demodulated with the double-difference Mueller matrices into calibrated Stokes $I$, $Q$, and $U$, with the calibration model of the nearest band ($675$\,nm) adopted for both narrowband filters.

Telescope and instrument polarization was modeled and subtracted using HD~49736 (Section~\ref{sec:scexao obs}), and the polarimetric efficiency $\epsilon$ and the absolute position angle offset were calibrated against HD~43384 ($\epsilon = 0.9953$ in H$\alpha$ and $1.0932$ in H$\alpha$\_cont). Here $\epsilon$ is the ratio of the measured to the catalog polarization of HD~43384, whose tabulated value is broadband \citep{Heiles2000}, so $\epsilon$ can exceed unity in a narrow band. Residual instrumental polarization at the star was removed with the post-hoc correction of the VAMPIRES DPP in its default \texttt{aperture} mode, which measures the fractional polarization within the stellar core ($r = 8$\,pix, $\simeq 0\farcs05$) and subtracts it scaled by Stokes $I$.

We transformed $Q$ and $U$ into azimuthal Stokes components \citep[e.g.,][]{Avenhaus2014,deBoer2016},
\begin{align}
Q_\phi &= -Q \cos(2\phi) - U \sin(2\phi), \\
U_\phi &= Q \sin(2\phi) - U \cos(2\phi),
\end{align}
where $\phi = \mathrm{atan2}(\Delta\mathrm{RA}, \Delta\mathrm{Dec}) + \Delta\theta$.
Minimizing $U_\phi^2$ over the disk region ($r = 10$--$40$\,pix) gives $\Delta\theta = -11\fdg93$ for H$\alpha$ and $-6\fdg50$ for H$\alpha$\_cont.
The minimization assumes that the disk signal is azimuthally polarized, as for single scattering, whereas \citet{Boccaletti2026} attributed the $U_\phi$ signal in their NIR data of AB~Aur to multiple scattering. Repeating the analysis with $\Delta\theta = 0$, i.e., with the absolute angle calibrated on HD~43384 only, lowers the median $\mathcal{R}_{\rm pol}$ of Section~\ref{sec:disk_variability} by $0.06$ and changes the pitch angles of $f_1$ in Section~\ref{sec:pdi_discussion} by less than $3^\circ$.
Separate offsets would rotate the vectors of the two filters relative to each other by $5\fdg43$, so we used a single reference angle for both. We chose the H$\alpha$\_cont value, because the continuum channel excludes the H$\alpha$ line, whose polarization varies between epochs \citep{Ababakr2017, Maiti2026}, while the post-hoc correction treats the star and the unresolved inner disk as unpolarized. In the H$\alpha$ maps this choice moves a fraction $\sin(2 \times 5\fdg43) \approx 0.19$ of $Q_\phi$ into $U_\phi$. The polarized intensity is $PI = \sqrt{Q_\phi^2 + U_\phi^2} = \sqrt{Q^2 + U^2}$, and all products were converted to Jy\,arcsec$^{-2}$ with the absolute calibration of Section~\ref{sec:photcal}, scaled to the stellar flux in the Stokes $I$ image because the Stokes images are the sum of the two cameras.

The post-hoc correction forces the unresolved core to zero polarization. An intrinsic polarization $p_\star$ of the star or of the inner disk inside that aperture is removed together with the instrumental term and reappears in the maps as $p_\star\cos(2\phi-2\theta_\star)$ added to $Q_\phi/I$, where $\theta_\star$ is its position angle. We therefore do not derive the polarization of AB~Aur itself, which would require a narrowband calibration of the polarimetric efficiency.

\subsection{CHARIS Data Reduction}

\subsubsection{Cube Extraction and Pre-processing}

CHARIS data reduction steps followed those previously performed for AB~Aur in \citet{Currie2022}. The CHARIS raw data were first extracted into wavelength-calibrated spectral cubes with the CHARIS Data Reduction Pipeline \citep{Brandt2017}.   Subsequent steps followed the CHARIS Data Processing Pipeline (CHARIS DPP) described in \citet{Currie2022}.  We registered the stellar position of every wavelength slice in a data cube from the satellite-spot positions produced by the SCExAO astrogrid.  For spectrophotometric calibration, we used the same SpeX 1--5\,$\mu$m spectrum used to calibrate AB~Aur data in \citet{Currie2022}.

Prior to PSF subtraction, we applied a frame-selection step to reject exposures taken under poorer AO corrections.    Because the coronagraph masks the star's position itself, we compared the satellite-spot signal to the median brightness of the stellar halo between 0\farcs{}2 and 0\farcs{}4 from the star in the first channel.  We retained the cubes whose satellite-spot flux was more than 15 times greater than the halo.  This selection retains $170/291$ (58\%) of the cubes, yielding an effective integration time of 1.46 hours and $\approx64\fdg9$ of field rotation.

\subsubsection{ADI Post-processing and Forward Modeling}
For PSF subtraction, we followed \citet{Currie2022} and applied a full-frame version of the Adaptive, Locally-Optimized Combination of Images (A-LOCI) algorithm \citep{Currie2023}, from 7.5~pix to 70~pix (0\farcs{}12--1\farcs{}13).  We adopted a rotation gap criterion of 1 FWHM, an optimization zone area containing the entire CHARIS field of view, and a singular value decomposition cutoff of 0.1 to significantly reduce the rank of the data set's covariance matrix and thus the ``aggressiveness'' of the reduction. Appendix~\ref{sec:charis_klip} shows KLIP reductions of the same data.

To assess spectrophotometric and astrometric biasing, we forward-modeled the data as described in \citet{Currie2018}.  Because AB~Aur~b is spatially extended, we adopted an empirical PSF model in \citet{Currie2022}, not a point-source PSF drawn from the satellite spots.  Forward-modeling showed that even for an extended source, the algorithm throughput ranged between 95\% and 99\% over the CHARIS wavelength channels.

\subsection{Results}
\subsubsection{ADI/SDI Product}
\label{sec:adi_results}

\begin{figure*}
    \centering
    \includegraphics[width=\linewidth]{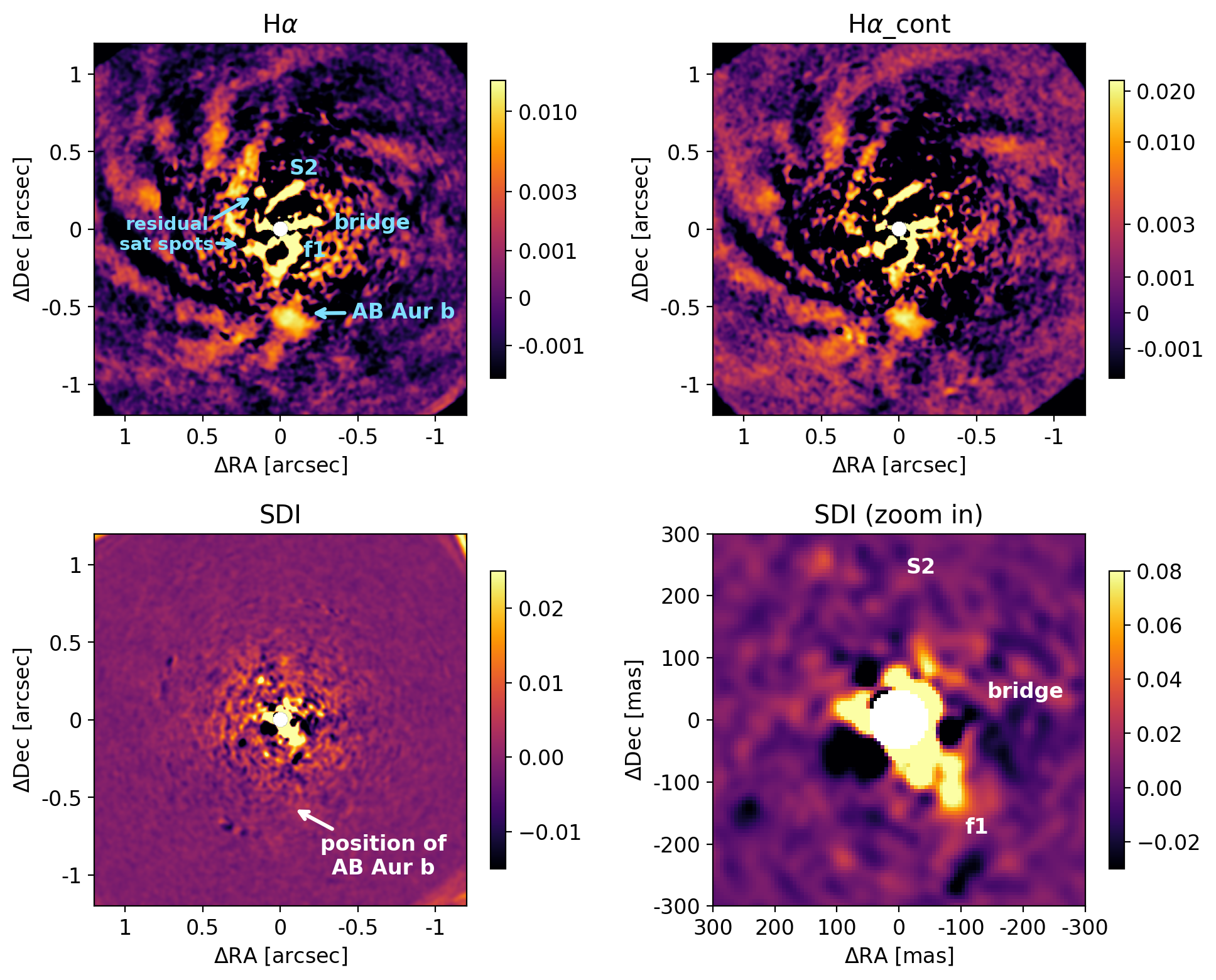}
    \caption{Post-processed VAMPIRES images of AB~Aur (KL=5). (Top left) Post-ADI H$\alpha$ image. (Top right) Post-ADI H$\alpha$\_cont image. (Bottom left) Post-SDI image (H$\alpha$ minus scaled H$\alpha$\_cont) showing the wide field of view. (Bottom right) Zoomed-in post-SDI image showing the inner disk structures. All images are smoothed with a Gaussian of $\sigma = 2$~pix, and the post-ADI images are shown with an asinh stretch.}
    \label{fig:vamp_postprocess}
\end{figure*}

\begin{figure}
    \centering
    \includegraphics[width=\linewidth]{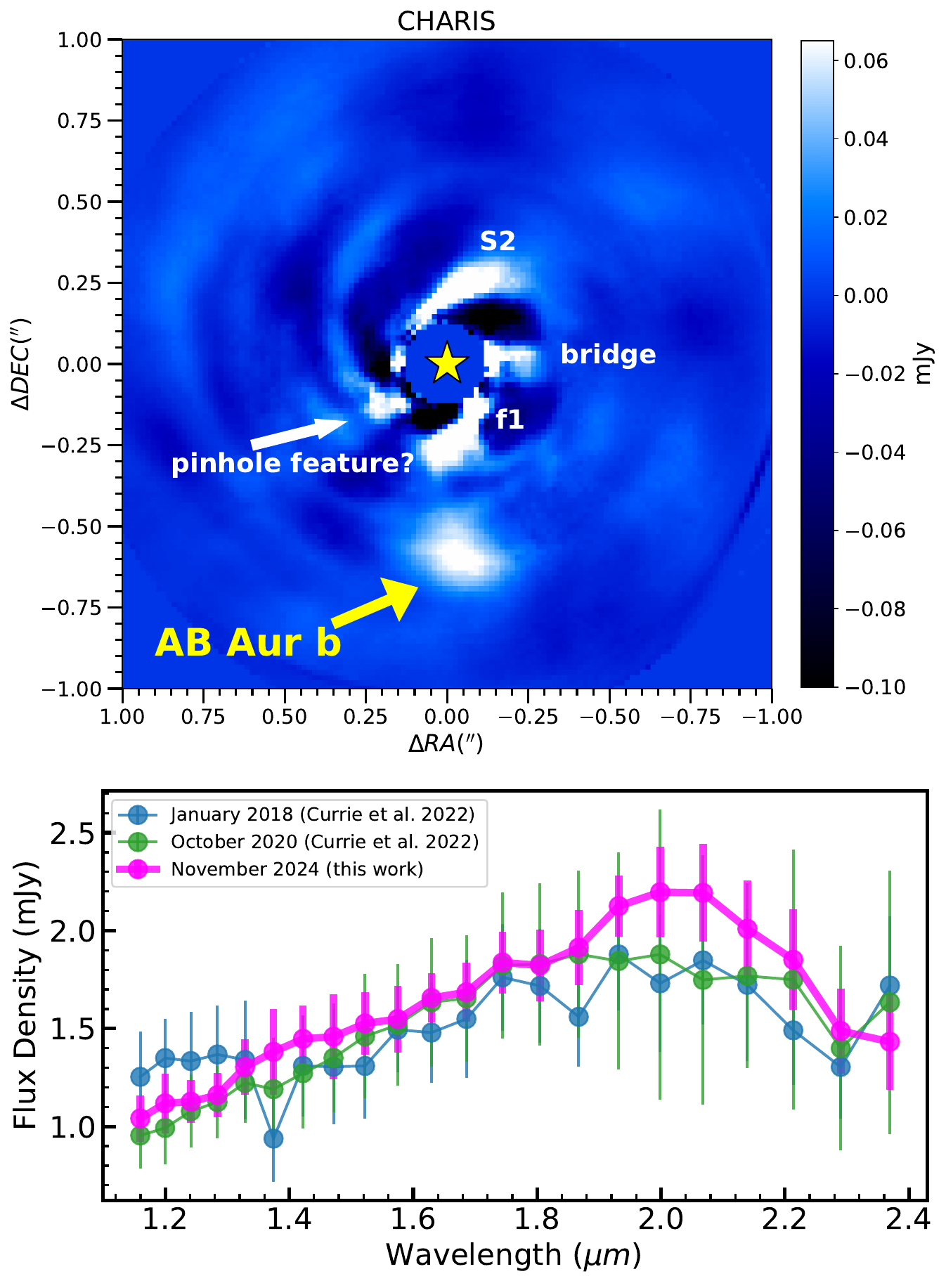}
    \caption{(Top) Wavelength-collapsed image of the post-processed CHARIS data that were simultaneously taken with the VAMPIRES H$\alpha$/H$\alpha$\_cont data sets. The main text describes the reduction parameters adopted, though other A-LOCI settings likewise revealed a high SNR ($>10\sigma$) detection of AB~Aur~b. \citet{Boccaletti2026} suggested a pinhole-like feature at the position labeled ``pinhole feature?''  (Bottom) Extracted spectrum of AB~Aur~b compared to spectra presented in \citet{Currie2022}.}
    \label{fig:charis_postprocess}
\end{figure}

Considering the trade-off between speckle suppression and preservation of disk features, we adopted KL=5 for both filters as the final reduction. At the separation of AB~Aur~b the extended-source limits at KL=5 are within $10\%$ of the deepest limits in both filters (Section~\ref{sec:contrast_results}), and KL=5 gives less self-subtraction of $f_1$ (ADI throughput of $0.43$ compared with $0.31$ at KL=10 in H$\alpha$).
Figure~\ref{fig:vamp_postprocess} shows the post-ADI and post-SDI images. AB~Aur~b was detected in both VAMPIRES channels, together with several spiral features.

As the light at its position includes a contribution of the protoplanetary disk, we followed \citet{Currie2022} and measured AB~Aur~b within a circular aperture of $0\farcs13$ in diameter with the background next to it, at offsets of $90$--$150$~mas in azimuth and within $50$~mas in radius. Its signal-to-noise ratio (SNR) is $10.3$ in H$\alpha$ and $9.5$ in H$\alpha$\_cont, with the noise from the same measurement at all position angles in images derotated with the opposite parallactic angles \citep[e.g.,][]{Pairet2019}. The disk is smeared out in these images but not fully removed, so the true SNR is higher. A Gaussian fit places AB~Aur~b at $r = 0\farcs573 \pm 0\farcs010$ and a position angle (PA) of $184\fdg6 \pm 0\fdg5$, $24$~mas from its position in the CHARIS data. The uncertainties include the calibration of the plate scale and the north angle \citep{Lucas2024}, which agrees with that of CHARIS within $0\fdg1$ in position angle and $1\%$--$2\%$ in separation for $\theta^1$~Ori~B, observed with both instruments on the same night.

After corrections for the throughput of this measurement ($0.96$, from injected sources of the extended model of Section~\ref{sec:contrast_extended}) and for the detector response (a factor of $2.6$ in H$\alpha$ and $2.5$ in H$\alpha$\_cont, Appendix~\ref{sec:lowlight_appendix}), the contrast of AB~Aur~b to the star in the same aperture is $1.7\times10^{-4}$ in H$\alpha$ and $1.5\times10^{-4}$ in H$\alpha$\_cont, and its flux densities are $1.01 \pm 0.21$ and $0.52 \pm 0.13$~mJy. The uncertainties combine the noise of the measurement ($10\%$ and $11\%$), the detector response ($17\%$) and the flux calibration ($7\%$ and $14\%$). The values depend on how the disk light is subtracted, and for the same reason we did not derive the size of AB~Aur~b. The SDI image shows no significant residual at its position.
In the SDI image, only the southern spiral (labeled $f_1$ in Section~\ref{sec:pdi_results}) retains a likely H$\alpha$ excess, with a nominal peak SNR of $4.3$ at the adopted KL=5 in the smoothed image of Figure~\ref{fig:vamp_postprocess} (noise estimated in the SDI image with the annuli of Section~\ref{sec:contrast}, with the $f_1$ sector excluded from the annulus). It is similar at KL=10 and 15. The excess coincides with the position of the $f_1$ arm in the post-ADI H$\alpha$ image (compared with the PDI image in Section~\ref{sec:disk_variability}). We therefore attribute the excess to the spiral and not to residual speckle noise. The other prominent disk features show no significant residual, as expected for scattered starlight (Section~\ref{sec:disk_variability}).

The H$\alpha$ excess at $f_1$ was first reported by \citet{Boccaletti2026} in the 2021 ZIMPOL data. We measured $f_1$ in each post-ADI image (KL=5) within $3$~pix of the $f_1$ arm fitted in $Q_\phi$ over $r = 0\farcs11$--$0\farcs18$ (Section~\ref{sec:pdi_discussion}, continued inward of $0\farcs13$), an aperture of $\approx 36 \times 110$~mas, and corrected each band for its ADI throughput ($0.43$ in H$\alpha$ and $0.44$ in H$\alpha$\_cont), measured by injecting a template with the $Q_\phi$ morphology of $f_1$ at other position angles. Relative to the total stellar flux in each band, $f_1$ has contrasts of $(4.7 \pm 1.1)\times10^{-4}$ in H$\alpha$ and $(2.3 \pm 1.1)\times10^{-4}$ in H$\alpha$\_cont, i.e., flux densities of $2.8$ and $0.8$~mJy, with the noise from the same aperture at other position angles. Subtracting the continuum flux density gives a line flux of $(14.1 \pm 2.5)\times10^{-15}$\,erg\,s$^{-1}$\,cm$^{-2}$ in the H$\alpha$ filter, and subtracting the continuum scaled by the stellar flux ratio, which removes starlight scattered with the stellar line-to-continuum ratio, leaves $(10.1 \pm 1.9)\times10^{-15}$\,erg\,s$^{-1}$\,cm$^{-2}$ ($5.0\sigma$, and $2.4\sigma$ at KL=10). The same aperture placed along the $S_2$ and bridge ridges gives no significant excess ($2.2\sigma$ and $0.3\sigma$).

We also easily detected AB~Aur~b with CHARIS (Figure~\ref{fig:charis_postprocess}) and the disk's spiral structure over the entire field of view.  Even including signal from the spirals into our estimate of the residual noise, we detected AB~Aur~b at an SNR $\sim$ 16: the true SNR is likely much higher (see \citealt{Dykes2024}).  We extracted AB~Aur~b's astrometry, spectrum, and photometry following \citet{Currie2022}.  
AB~Aur~b lies at $r$ = 0\farcs592 $\pm$ 0\farcs004, PA = 186\fdg09 $\pm$ 0\fdg40: i.e., displaced counterclockwise of its 2020--2021 position in \citet{Currie2022} by $2^{\circ}$--$3\fdg5$.  
AB~Aur~b's brightness is comparable to previous measurements -- $J$, $H$, and $K_{\rm s}$ = 15.34 $\pm$ 0.12, 14.50 $\pm$ 0.10, and 13.81 $\pm$ 0.13 -- and the shape of its spectrum is consistent with those found before (bottom panel in Figure~\ref{fig:charis_postprocess}).

An arm-like feature extends from the central star to the southeast in both the VAMPIRES and CHARIS ADI post-processed images. In the CHARIS image it lies at the broadened structure on $S_1$ that \citet{Boccaletti2026} described as a pinhole-like feature (labeled ``pinhole feature?'' in Figure~\ref{fig:charis_postprocess}). ADI self-subtraction suppresses the azimuthally extended parts of $S_1$, so the feature likely traces this segment of the spiral as distorted by the ADI processing.

\subsubsection{PDI Product}
\label{sec:pdi_results}

\begin{figure*}[t]
    \centering
    \includegraphics[width=\linewidth]{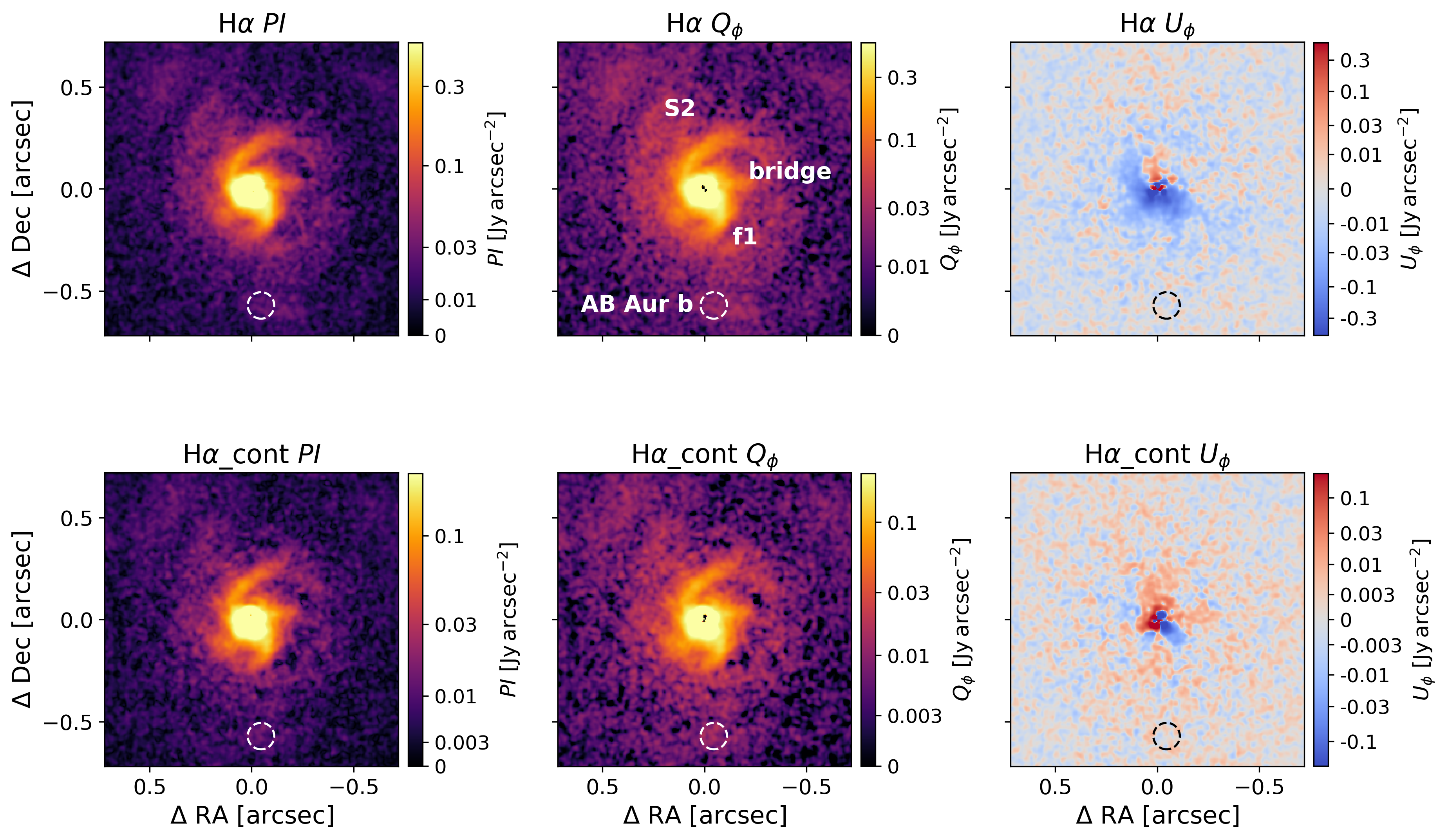}
    \caption{VAMPIRES PDI images of AB~Aur in H$\alpha$ ($\lambda_{\mathrm c} = 656.3$\,nm, top row) and H$\alpha$\_cont ($\lambda_{\mathrm c} = 647.7$\,nm, bottom row). From left to right the panels show polarized intensity ($PI$), azimuthal Stokes $Q_\phi$, and residual Stokes $U_\phi$. Following the nomenclature of \citet{Boccaletti2020, Boccaletti2026}, the northern arm, the inner tip of their western spiral, is labeled ``$S_2$'', the western connection is labeled ``bridge'', and the southern inner spiral arm is labeled ``$f_1$''. The residual $U_\phi$ is minimal relative to $Q_\phi$ in H$\alpha$\_cont, whereas in H$\alpha$ the common reference angle moves part of $Q_\phi$ into $U_\phi$ (Section~\ref{sec:pdi_reduction}). The images are smoothed with a Gaussian of $\sigma = 1.5$~pix and shown with an asinh stretch. The dashed circles mark AB~Aur~b.}
    \label{fig:vamp_pdi_results}
\end{figure*}

Figure~\ref{fig:vamp_pdi_results} presents the calibrated polarized intensity ($PI$), azimuthal Stokes $Q_\phi$, and residual Stokes $U_\phi$ images for both H$\alpha$ and H$\alpha$\_cont. As PDI does not suffer from geometric ADI self-subtraction or azimuthal filtering, the northern tip of the $S_2$ spiral (S2a in \citealt{Boccaletti2026}), the western connection that \citet{Boccaletti2026} labeled the bridge (hereafter the bridge), and the southern $f_1$ spiral at the inner root of $S_1$ (within their S1a) are detected. The extended outer $S_1$ arm (their S1b) is not detected in high-contrast PDI.

Combining each feature over its independent resolution elements gives SNR $\approx 13$ for $f_1$, $14$ for $S_2$ and $7$ for the bridge, including the smooth polarized light of the disk (Appendix~\ref{sec:ridge_extraction_appendix}).

\subsection{Calculating Detection Limits}
\label{sec:contrast}

We derived VAMPIRES $5\sigma$ contrast limits with two definitions, the conventional point-source limit appropriate for an unresolved companion and an extended-source limit tailored to a spatially resolved, AB~Aur~b--like morphology. 
Both limits share the same KLIP reduction (Section~\ref{sec:klip}) and the same annular $5\sigma$ noise estimator, which measures the noise as the standard deviation in annuli $10$~pix wide at steps of $10$~pix and applies the Student-$t$ small-sample correction for the number of $10$-pix resolution elements in each annulus \citep{Mawet2014}. The spiral arms and the negative sidelobes that ADI produces next to them raise the noise of the post-ADI images, even with AB~Aur~b masked within $0\farcs15$ of its position. With the noise of images derotated with the opposite parallactic angles, in which the disk is smeared out (Section~\ref{sec:adi_results}), the extended-source limits at KL=5 are $1.3$--$1.4$ times deeper at the separation of AB~Aur~b, while the point-source limits change by less than $5\%$ (top panels of Figure~\ref{fig:contrast_vamp}). We adopted this noise for the final limits (bottom panels of Figure~\ref{fig:contrast_vamp}). They are still conservative, because the disk is not fully removed. The two limits differ in the injected source model, in the reference stellar flux, and in the image on which signal and noise are measured, the unsmoothed KLIP image for the point-source limit and the KLIP image smoothed with a Gaussian of $\sigma=3$~pix for the extended-source limit.

\subsubsection{Point-source Limit}
\label{sec:contrast_point}
We calculated the point-source contrast limit from the post-processed data with \texttt{pyKLIP} \citep{pyklip}.
We injected artificial point sources into the frame-selected, pre-ADI cubes as Gaussian sources with the measured PSF FWHM and peak amplitude
\begin{equation}
P_{\mathrm{inj}}(r) = P_{\star}\,C_{\mathrm{fake}}(r),
\end{equation}
where $P_{\star}$ is the amplitude of a Moffat fit to the empirical stellar PSF and $C_{\mathrm{fake}}(r)$ is the requested injection contrast, stepped down with separation.
We injected sources at six position angles at each separation from $5$ to $295$~pix in steps of $10$~pix.
We processed the injected cubes with the identical KL configuration used for the science data and measured the algorithm throughput by fitting a two-dimensional Gaussian at each recovered position and taking the azimuthal median,
\begin{equation}
T(r) = \frac{\mathrm{median}_{\theta}\,P_{\mathrm{rec}}(r,\theta)}
            {P_{\star}\,C_{\mathrm{fake}}(r)}.
\end{equation}
Here $P_{\mathrm{rec}}(r,\theta)$ is the fitted peak of the recovered source at separation $r$ and position angle $\theta$.
We obtained the raw $5\sigma$ noise curve from the unsmoothed KL image derotated with the opposite parallactic angles, $I_{\mathrm{opp}}$, normalized by $P_{\star}$,
\begin{equation}
C_{\mathrm{raw}}^{\mathrm{pt}}(r)
  = \mathcal{N}_{5\sigma}\!\left[\frac{I_{\mathrm{opp}}}{P_{\star}}\right](r),
\end{equation}
using the noise estimator $\mathcal{N}_{5\sigma}$ of Section~\ref{sec:contrast}.
The throughput-corrected point-source limit is
\begin{equation}
C_{\mathrm{lim}}^{\mathrm{pt}}(r)
  = \frac{C_{\mathrm{raw}}^{\mathrm{pt}}(r)}{T(r)} ,
\label{eq:cpt}
\end{equation}
where the raw and throughput curves are matched by physical separation before division.  This limit is a peak-to-peak flux ratio, comparing the peak of an unresolved companion to the peak of the stellar PSF. Injecting the empirical PSF instead of the Gaussian gives limits shallower by $4\%$ (H$\alpha$) and $6\%$ (H$\alpha$\_cont) at the separation of AB~Aur~b and by $11\%$ and $13\%$ at $0\farcs15$.

\subsubsection{Extended-source Limit}
\label{sec:contrast_extended}

Because AB~Aur~b is spatially resolved \citep{Currie2022}, we defined the extended-source limit as a total-flux contrast, the integrated flux of an AB~Aur~b--like source detected at $5\sigma$ divided by the integrated flux of the star. The source model is a circular two-dimensional Gaussian with a half-width at half maximum (HWHM) of $0\farcs045$ ($\mathrm{FWHM}=0\farcs090$, $\sigma\simeq6.5$~pix), the deconvolved radius of AB~Aur~b in the CHARIS data \citep{Currie2022}, convolved with the empirical stellar PSF of each filter, including its halo out to $170$~pix, and normalized to unit sum ($\hat{S}$).

We added $F_{\mathrm{inj}}\,\hat{S}$ to every pre-ADI frame at a fixed sky position angle $\theta_{\mathrm{sky}}$, which corresponds to $\theta_i=\theta_{\mathrm{sky}}-q_i$ in exposure $i$ of parallactic angle $q_i$.
We injected one source per separation at position angles chosen to avoid overlap and reduced the cubes with the same {\tt pyKLIP} configuration as the science data. The source response is the low-pass-filtered source-only residual at the injected position $\boldsymbol{x}_{\mathrm{fake}}$ per unit injected total flux,
\begin{equation}
R(r) = \frac{\mathcal{G}\!\left[
       I^{\mathrm{fake}}_{\mathrm{KLIP}} - I^{\mathrm{orig}}_{\mathrm{KLIP}}
       \right](\boldsymbol{x}_{\mathrm{fake}})}{F_{\mathrm{inj}}(r)} ,
\end{equation}
where $\mathcal{G}$ is the $\sigma=3$~pix low-pass filter. As the extended-source analog of $T(r)$, $R(r)$ includes both the spatial spreading of the template and the ADI self-subtraction. With $\sigma_{5\sigma}(r)$ the $5\sigma$ noise of the filtered $I_{\mathrm{opp}}$ in the same annuli as for the point-source limit, the faintest detectable source has total flux $F_{\min}(r)=\sigma_{5\sigma}(r)/R(r)$, and the total-flux contrast limit is
\begin{equation}
C^{\mathrm{ext}}_{\mathrm{lim}}(r)
  = \frac{F_{\min}(r)}{F_{\star}}
  = \frac{\sigma_{5\sigma}(r)}{R(r)\,F_{\star}} ,
\end{equation}
with $F_{\star}$ the stellar flux of the empirical PSF within a radius of $170$~pix ($1\farcs0$), after subtraction of the median background in an annulus of $180$--$200$~pix.

A point source shares the PSF of the star, so its peak contrast (Eq.~\ref{eq:cpt}) equals its total-flux contrast, and the two limits can be compared directly. The extended template spreads its flux over a larger area than the PSF core, which makes the extended-source limit shallower (Section~\ref{sec:contrast_results}).

\subsection{Contrast Results}
\label{sec:contrast_results}

\begin{figure*}
    \centering
    \includegraphics[width=\linewidth]{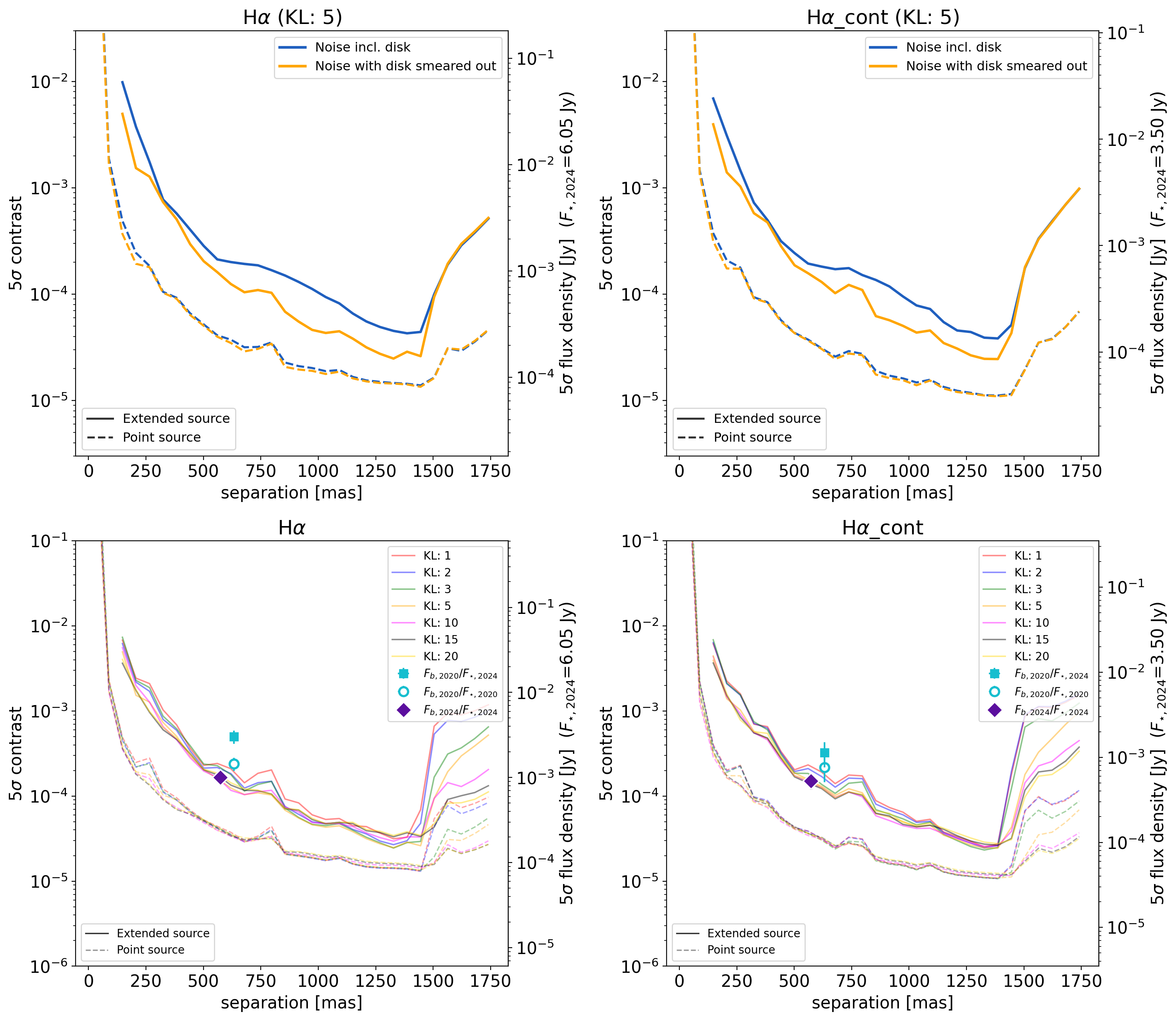}
    \caption{$5\sigma$ contrast limits for VAMPIRES H$\alpha$ and H$\alpha$\_cont data as a function of angular separation. The top panels compare the limits at KL=5 with the noise of the post-ADI images, which includes the disk (blue), and with the noise of images derotated with the opposite parallactic angles, in which the disk is smeared out (orange). The bottom panels show the limits with the latter noise for different numbers of KL modes. The dashed and solid curves show the point-source and extended-source limits, respectively. For comparison, the 2020 flux densities of AB~Aur~b in each filter \citep{Currie2022} are shown in the bottom panels divided by the 2024 stellar flux densities (squares) and by the 2020 stellar flux densities adopted by \citet{Currie2022} (circles), drawn $40$~mas farther out for clarity. Purple diamonds show the 2024 contrasts of AB~Aur~b within $0\farcs13$ in diameter (Section~\ref{sec:adi_results}). The solid curves refer to the total flux of the source model, about $1.4$ times the flux in this aperture. The right axes give the limits in flux density for the 2024 stellar flux densities.}
    \label{fig:contrast_vamp}
\end{figure*}

Figure~\ref{fig:contrast_vamp} presents the contrast curves. 
For point sources, the limits are $\approx3$--$4\times10^{-4}$ at $0\farcs15$ and $\approx4$--$5\times10^{-5}$ at $0\farcs5$ in both filters.

At the separation of AB~Aur~b in the VAMPIRES images, $573$~mas, the adopted (KL=5) point-source limits are $3.9\times10^{-5}$ in H$\alpha$ and $3.5\times10^{-5}$ in H$\alpha$\_cont, while the corresponding extended-source limits are $1.5\times10^{-4}$ in both filters, about four times shallower. The extended-source values apply to the adopted circular, PSF-convolved Gaussian template of $0\farcs045$ HWHM and to its total flux. A different size, ellipticity, or non-Gaussian morphology would yield a different response $R(r)$ and thus a different limit.

\section{VLT/SPHERE/ZIMPOL data} \label{sec:zimpol}

\subsection{Archival Data}
\label{sec:zimpol_archival}

We analyzed archival observations of AB~Aur obtained with VLT/SPHERE/ZIMPOL \citep{Schmid2018} on 2021 October~30~UT, the data set also presented by \citet{Boccaletti2026}.
The observations were carried out in pupil-stabilized mode (for ADI) behind a Lyot coronagraph ($\simeq156$~mas in diameter) in both channels, with the two ZIMPOL arms recording simultaneously in the narrowband H$\alpha$ filter (\mbox{N\_H$\alpha$}, $\lambda_{\mathrm c}\simeq656.5$~nm, equivalent width $0.75$~nm) and in the adjacent continuum filter (\mbox{Cnt\_H$\alpha$}, $\lambda_{\mathrm c}\simeq644.9$~nm, equivalent width $3.83$~nm, \citealt{Schmid2017}), at the ZIMPOL plate scale of $3.6~\mathrm{mas\,pix^{-1}}$.
We used the $49$ full-length science exposures of the sequence, each with an effective exposure time of 120~seconds, for a total on-source integration of $\simeq5.9\times10^{3}$~seconds ($\simeq98$~min) per filter and a field rotation of $28\fdg1$.

\subsection{Data Reduction}
\label{sec:zimpol_reduction}

\citet{Boccaletti2026} carried out the ADI reduction without masking the supports of the suspended focal-plane Lyot mask, so the final images retain the associated quasi-static residual noise. We instead masked the supports in the detector frame prior to ADI post-processing (Section~\ref{sec:zimpol_spider}).

The benefit is that the strong, temporally quasi-static residuals of the supports are removed from both the KL basis and the combined image, so the reduced frames are free of the bright structures that would otherwise dominate the noise along those position angles. The cost is that the supports are fixed in the detector frame while a sky-fixed source rotates with the field. The frames in which a source falls on a masked leg carry no information at its position (Section~\ref{sec:zimpol_spider}).

\subsubsection{Pre-processing with EsoRex}
\label{sec:zimpol_esorex}

The raw frames were pre-processed with the European Southern Observatory (ESO) SPHERE/ZIMPOL pipeline through the \texttt{EsoRex} interface, applying the default pre-processing calibrations, shifting each 15~s frame by the dither offset recorded in its header, and derotating it by its parallactic angle. The pipeline averaged the eight frames of each exposure and delivered one calibrated intensity image per exposure for each of the two filters, oriented north up without the true-north correction, which we applied after ADI (Section~\ref{sec:zimpol_klip}).

To perform ADI we re-projected the pipeline products back into the detector frame, in which the supports of the Lyot mask are stationary.  We rotated each exposure back by its mean parallactic angle, paired the H$\alpha$ and continuum exposures by acquisition time, and kept the full-length ($120$~seconds) science exposures, yielding $49$ paired frames and their per-frame parallactic angles. We cropped the frames to $801\times801$~pix ($\simeq2\farcs9$ on a side) centered on the star. The parallactic-angle information was retained for the subsequent derotation.

\subsubsection{Masking of the Lyot-mask Supports}
\label{sec:zimpol_spider}

In the detector frame the four supports of the Lyot mask are fixed in position \citep[see Figure D.1 in][]{Boccaletti2026}. We located them from the azimuthal intensity profile of the median-combined cube, finding four legs with the expected $\simeq90^{\circ}$ spacing. We placed a $\simeq21$~pix-width ($\simeq76$~mas) mask along each leg and replaced the masked pixels with \texttt{NaN} in every frame before PSF subtraction, so that the residuals of the supports are excluded from the input data to \texttt{pyKLIP}. At the separation of AB~Aur~b the mask subtends $\pm3\fdg6$--$3\fdg8$ and the companion crosses one leg during the sequence, so $13$ of the $49$ frames in each filter, covering $7\fdg0$ of the $28\fdg1$ field rotation, are blank at its position.

\subsubsection{ADI Post-processing}
\label{sec:zimpol_klip}

We performed {\tt pyKLIP} ADI post-processing using the masked pre-ADI cubes. 
We ran the reduction in ADI mode over a single annulus and subsection with a minimum rotation gap of $3^{\circ}$ and adopted KL=5, as for the VAMPIRES data, but with the high-pass filter of {\tt pyKLIP} (default size). The \texttt{NaN}-masked pixels were ignored by the projection and propagated as gaps through the reduction. We corrected the ADI outputs for the true-north angle of each camera (C. Ginski et al., in preparation).

We also applied SDI reduction to the post-ADI N\_H$\alpha$ and Cnt\_H$\alpha$ images in the same manner as the VAMPIRES data set (see Section~\ref{sec:klip}), with the stellar fluxes measured within $1\farcs0$ ($278$~pix) of the flux calibration frames.

\subsubsection{Results} 
\label{sec:zimpol_result}

\begin{figure*}
    \centering
    \includegraphics[width=\linewidth]{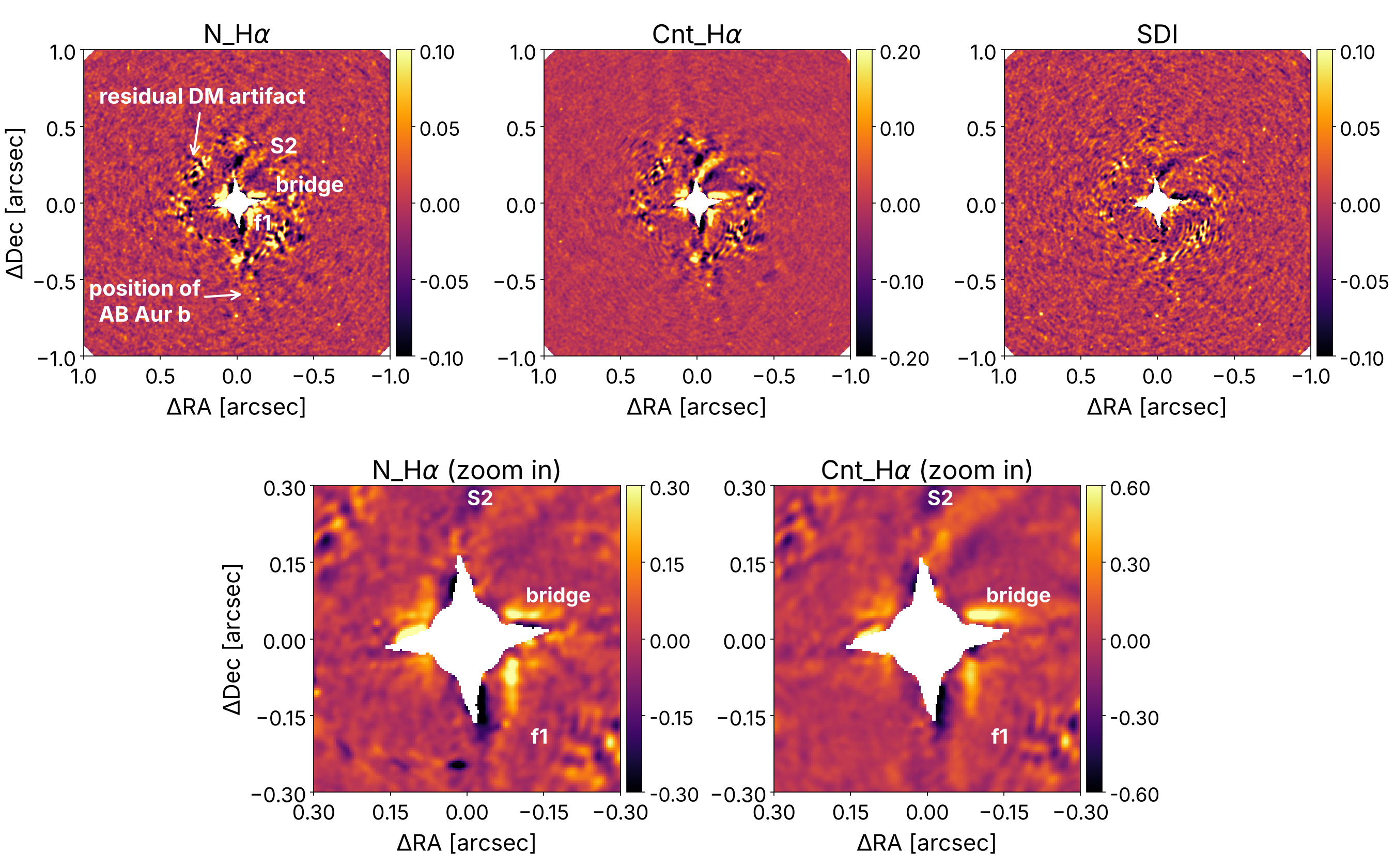}
    \caption{Post-processed archival VLT/SPHERE/ZIMPOL images of AB~Aur at KL=5. (Top) Post-ADI N\_H$\alpha$ (left), post-ADI Cnt\_H$\alpha$ (middle) and post-SDI (N\_H$\alpha$ minus scaled Cnt\_H$\alpha$, right) images. (Bottom) Zoomed-in post-ADI N\_H$\alpha$ (left) and Cnt\_H$\alpha$ (right) images. The supports of the Lyot mask are masked prior to PSF subtraction, and all images are smoothed with a Gaussian filter ($\sigma \approx 1.5$~pix).}
    \label{fig:zimpol_postprocess}
\end{figure*}

Figure~\ref{fig:zimpol_postprocess} presents the post-ADI images of the N\_H$\alpha$ (upper left) and Cnt\_H$\alpha$ (upper middle) data at the adopted KL=5, the post-SDI image (upper right), and zoomed post-ADI images in the two filters (bottom).
With the same data as \citet{Boccaletti2026}, our masked reduction does not detect AB~Aur~b in either filter.
Our processing also resulted in clearer detections of the spirals ($f_1$ and $S_2$) in both filters. However, after SDI reduction the $f_1$ feature, which shows a likely H$\alpha$ excess in the VAMPIRES data, is marginally detected while the $S_2$ feature, which is consistent with the stellar H$\alpha$/H$\alpha$\_cont ratio in the VAMPIRES data, shows a negative signal. The negative residual likely reflects over-subtraction, because ADI self-subtraction need not affect the two filters equally while SDI applies a single scale factor.  

In standard high-contrast imaging reductions, contrast limits are calculated as an azimuthally averaged radial profile. In the present ZIMPOL data set, however, a standard 1D contrast curve is not representative and introduces systematics. The static mask of the supports makes the effective exposure vary with position angle (Section~\ref{sec:zimpol_spider}). To evaluate the practical detectability of AB~Aur~b without relying on biased 1D contrast curves, we instead performed forward modeling (Appendix~\ref{sec:zimpol_injection_appendix}). We adopted $r = 0\farcs597$ and $\mathrm{PA} = 184\fdg7$ for the position of AB~Aur~b, interpolated linearly in time between the positions measured with CHARIS in 2020 October \citep{Currie2022} and 2024 November (Section~\ref{sec:adi_results}). We injected an extended companion model ($\mathrm{FWHM} = 90$\,mas) at this position under three brightness scenarios based on (1) the \citet{Currie2022} discovery-epoch contrast, (2) the \citet{Currie2022} companion flux density evaluated against the 2021 stellar flux density of the same ZIMPOL data \citep{Boccaletti2026}, and (3) the flux that \citet{Boccaletti2026} measured at the position of AB~Aur~b. 

Using aperture photometry at the location of AB~Aur~b, with the noise measured in apertures at the same separation, we found that the companion would have been recovered at SNR $= 8.3$ (N\_H$\alpha$) and $15.6$ (Cnt\_H$\alpha$) if it had kept its 2020 contrast (Case~1), and at SNR $= 9.4$ and $31.6$ if it had kept its 2020 flux density (Case~2). A source at the flux measured by \citet{Boccaletti2026} (Case~3) would give SNR $\le 0.9$. Scaling the Case~1 recoveries to $5\sigma$ puts the ZIMPOL extended-source contrast at $\approx 1.4\times10^{-4}$ in N\_H$\alpha$ and $\approx 7.0\times10^{-5}$ in Cnt\_H$\alpha$, against $1.5\times10^{-4}$ in both filters for VAMPIRES (Section~\ref{sec:contrast_results} and Figure~\ref{fig:contrast_vamp}). In flux density the ZIMPOL limits are $\approx 1.6$ and $\approx 0.18$\,mJy for the 2021 stellar flux densities (Appendix~\ref{sec:zimpol_injection_appendix}), against $0.93$ and $0.53$\,mJy for VAMPIRES.

\section{Discussion} \label{sec:discussion}

\subsection{Multi-epoch Optical Variability and the Nature of AB~Aur~b}
\label{sec:abaurb_variability}

Table~\ref{tab:abaurb_multiepoch} collects the flux densities of the star and the companion measured since 2020 with different instruments and filters. Between the VAMPIRES epochs of 2020 October \citep{Currie2022} and 2024 November the flux density of AB~Aur~b decreased by factors of $3.0 \pm 0.8$ in H$\alpha$ and $2.2 \pm 0.9$ in the continuum, and that of the star by factors of $2.1$ and $1.5$. In the 2024 images AB~Aur~b is an extended source (Figure~\ref{fig:vamp_postprocess}), as in the images of \citet{Currie2022}, with no sign of a large change in its shape.

In the archival 2021 October ZIMPOL data AB~Aur~b is not detected, and forward modeling shows that the companion would have been recovered had it kept either its 2020 contrast or its 2020 flux density (Section~\ref{sec:zimpol_result}). The companion was therefore fainter in 2021 than in 2020. The continuum gives the stronger constraint. The limit of $0.18$\,mJy is six times lower than the flux density of AB~Aur~b in 2020 and three times lower than that in 2024, whereas the star was only $2.0$ and $1.4$ times fainter than in these epochs. The limit is weaker for a source more extended than the adopted $\mathrm{FWHM} = 90$\,mas, and the comparison with 2024 depends on the correction for the detector response (Appendix~\ref{sec:lowlight_appendix}).

Over the five HST/WFC3 F656N epochs from 2023 January to 2024 March, AB~Aur~b varied by a factor of approximately $4.3$ while the stellar F656N brightness changed by only $\sim 15\%$ \citep{Bowler2025}. For a star with strong H$\alpha$ emission the in-band flux density depends on the filter width, so values from different filters differ systematically even when the star does not change. The two VAMPIRES epochs share the same filters, but the stellar flux densities were calibrated differently, from an empirical AB~Aur spectrum in 2020 \citep{Currie2022} and from a same-night standard-star transfer in 2024 (Appendix~\ref{sec:photcal_appendix}). The 2020 data were also taken with different detectors, to which the correction of Appendix~\ref{sec:lowlight_appendix} does not apply. \citet{Currie2025} argued that the F656N photometry of \citet{Bowler2025} does not appear to consider the disk background, which is one possible source of differences from the VAMPIRES values. With these caveats, the companion has varied by larger factors than the star across these epochs.

The values in Table~\ref{tab:abaurb_multiepoch} are in-band flux densities. From the 2020 VAMPIRES photometry \citep{Currie2022}, the difference between the H$\alpha$ and continuum flux densities of AB~Aur~b times the bandwidth of the H$\alpha$ filter ($6.96\times10^{11}$\,Hz) gives an H$\alpha$ line flux of $(1.31 \pm 0.45)\times10^{-14}$\,erg\,s$^{-1}$\,cm$^{-2}$. Scaling the continuum by the stellar ratio of the two flux densities in 2020 ($2.42$) before the subtraction, which assumes that the continuum of the companion is entirely scattered starlight, gives $(0.20 \pm 0.72)\times10^{-14}$\,erg\,s$^{-1}$\,cm$^{-2}$. For 2024 the same two estimates are $(3.4 \pm 1.7)\times10^{-15}$ and, with the stellar ratio of $1.73$, $(0.8 \pm 2.1)\times10^{-15}$\,erg\,s$^{-1}$\,cm$^{-2}$. The line-to-continuum ratio of AB~Aur~b therefore agrees with that of the star within the uncertainties in both epochs. \citet{Boccaletti2026} reported $F_{\mathrm{H\alpha}} = 6.5\times10^{-16}$\,erg\,s$^{-1}$\,cm$^{-2}$ at the position of AB~Aur~b in 2021, a flux below the detection limit of our reduction (Case~3 in Section~\ref{sec:zimpol_result}).

\begin{table*}[t]
\centering
\caption{Flux densities of AB~Aur and AB~Aur~b since 2020.}
\label{tab:abaurb_multiepoch}
\begin{tabular}{lllcccl}
\toprule
Epoch & Instrument & Filter & Width [nm] & $F_\star$ [Jy] & $F_b$ [mJy] & Reference \\
\midrule
2020 Oct                  & SCExAO/VAMPIRES & H$\alpha$       & $1.0$  & $12.56$          & $3.01 \pm 0.53$ & \citealt{Currie2022} \\
                          &                 & H$\alpha$\_cont & $2.0$  & $5.2$            & $1.13 \pm 0.37$ & \citealt{Currie2022} \\
2021 Oct                  & SPHERE/ZIMPOL   & N\_H$\alpha$    & $0.75$ & $11.1$           & $\le 1.6$       & This work$^{\rm a}$ \\
                          &                 & Cnt\_H$\alpha$  & $3.83$ & $2.57$           & $\le 0.18$      & This work$^{\rm a}$ \\
2022 Feb--Mar (E0)        & HST/WFC3        & F656N           & $1.77$ & $10.54 \pm 0.17$ & $2.29 \pm 0.26$ & \citealt{Bowler2025}$^{\rm b}$ \\
2023 Jan--2024 Mar (E1--E5) & HST/WFC3      & F656N           & $1.77$ & $7.8$--$8.9$     & $1.5$--$6.5$    & \citealt{Bowler2025} \\
2024 Nov                  & SCExAO/VAMPIRES & H$\alpha$       & $1.0$  & $6.05 \pm 0.41$  & $1.01 \pm 0.21$ & This work$^{\rm c}$ \\
                          &                 & H$\alpha$\_cont & $2.0$  & $3.50 \pm 0.47$  & $0.52 \pm 0.13$ & This work$^{\rm c}$ \\
\midrule
\multicolumn{4}{l}{Ratio 2020/2024, VAMPIRES H$\alpha$}       & $2.1 \pm 0.1$ & $3.0 \pm 0.8$ & This work \\
\multicolumn{4}{l}{Ratio 2020/2024, VAMPIRES H$\alpha$\_cont} & $1.5 \pm 0.2$ & $2.2 \pm 0.9$ & This work \\
\multicolumn{4}{l}{Ratio 2020/2021, H$\alpha$\_cont and Cnt\_H$\alpha$} & $2.0$ & $\ge 6.3$ & This work \\
\multicolumn{4}{l}{Ratio 2024/2021, H$\alpha$\_cont and Cnt\_H$\alpha$} & $1.4 \pm 0.2$ & $\ge 2.9$ & This work \\
\bottomrule
\end{tabular}
\vspace{1ex}
\parbox{\textwidth}{\footnotesize Notes. $^{\rm a}$Stellar values from the band fluxes of \citet{Boccaletti2026} divided by the filter equivalent widths (Appendix~\ref{sec:zimpol_injection_appendix}). $^{\rm b}$Re-reduction of the data of \citet{Zhou2022}. The E1--E5 entries give the range over those epochs. $^{\rm c}$AB~Aur~b within an aperture of $0\farcs13$ in diameter (Section~\ref{sec:adi_results}). The total flux densities of the extended model, to which the 2021 limits refer, are $1.4$ times higher.
Widths are $\Delta\lambda$ for VAMPIRES (Section~\ref{sec:scexao obs}), the equivalent widths for ZIMPOL (Section~\ref{sec:zimpol_archival}), and the effective width for F656N \citep{Zhou2025}. The broader F656N bandpass includes more of the continuum under the line. Upper limits are $5\sigma$ extended-source limits (Section~\ref{sec:zimpol_result}).
\citet{Currie2022} quote no uncertainty on the 2020 stellar fluxes, so the ratio uncertainties of the star propagate the 2024 calibration only.}
\end{table*}

\subsubsection{Physical Interpretation}

We regard the changes in Table~\ref{tab:abaurb_multiepoch} as a sign of optical variability of AB~Aur~b. Starlight scattered by dust with fixed geometry and illumination varies by the same factor as the star. The two VAMPIRES epochs alone do not exclude this scenario, but the 2021 epoch disfavors it, because AB~Aur~b would have been detected at its 2020 contrast. The three epochs extend to a four-year baseline the host-decoupled variability that \citet{Bowler2025} found between HST epochs as little as 13 days apart.
Factor-of-few H$\alpha$ variability decoupled from the host star is also seen in the confirmed PDS~70 protoplanets \citep[e.g.,][]{Close2025pds70, Zhou2025}, which orbit within a cleared cavity in direct view of the star, whereas material between the star and AB~Aur~b can modulate the illumination of AB~Aur~b.
The Balmer-break photometry that \citet{Zhou2023} interpreted as dust-scattered starlight (see also \citealt{Zhou2022} and Section~\ref{sec: Introduction}) did not include H$\alpha$ imaging simultaneous with its continuum bands, and previous multi-epoch work concentrated on H$\alpha$ line variability. The VAMPIRES epochs add a same-filter baseline in the adjacent continuum. The continuum, which involves no line emission, shows the same trend as H$\alpha$ and was fainter in 2021, so part of its flux in 2020 and 2024 was not static scattered starlight either. Accreting material radiates continuum as well as line emission \citep[e.g.,][]{Zhu2015}, and a varying accretion luminosity would move both optical channels together.

A change in the accretion rate $\dot{M}$, one of the explanations that \citet{Bowler2025} proposed for the H$\alpha$ variability across the HST epochs, can account for this variation, because the accretion luminosity is proportional to $\dot{M}$ at a given mass and radius. If accretion powered the whole continuum of 2024 ($\nu L_\nu \approx 2\times10^{-3}\,L_\odot$), it would require $\dot{M} \approx 2\times10^{-6}\,M_{\rm J}$\,yr$^{-1}$ for a mass of $9\,M_{\rm J}$ and a radius of $2.75\,R_{\rm J}$, for which \citet{Currie2022} derived $1.1\times10^{-6}\,M_{\rm J}$\,yr$^{-1}$. However, the line-to-continuum ratio of AB~Aur~b is close to that of the star and allows a large contribution of scattered starlight, so the fraction powered by accretion is not known. We therefore regard the variation of the continuum as a potential signature of a variable accretion rate.

Spectroscopy with the VLT Multi Unit Spectroscopic Explorer (MUSE) in 2022 October--November resolved the line at the companion position into blueshifted emission and a redshifted negative component \citep{Currie2025}. Both components fall within the VAMPIRES H$\alpha$ filter, where the reported fluxes add up to $(-5.4 \pm 1.3)\times10^{-15}$\,erg\,s$^{-1}$\,cm$^{-2}$. The 2024 line flux relative to the stellar ratio is $2.5\sigma$ higher than this sum, a hint that the line varied as well, although the MUSE fluxes are relative to the disk and not to the star. The nearly stellar line-to-continuum ratio in our images is consistent with the combination of scattered light, continuum and line emission that \citet{Currie2025} favored for the narrowband detections.
The MUSE data bound the companion continuum at an intermediate epoch.
If the redshifted residual at $6562.8$--$6565.1$\,\AA{} is absorption, its reported flux of $1.36\times10^{-14}$\,erg\,s$^{-1}$\,cm$^{-2}$ \citep{Currie2025}, spread over a conservatively assumed width of $\approx 3.5$\,\AA{} for the affected $1.25$\,\AA{} MUSE channels, places the 2022 continuum at or above $3.9\times10^{-15}$\,erg\,s$^{-1}$\,cm$^{-2}$\,\AA$^{-1}$, or $5.6$\,mJy, about ten times the flux density of 2024.
The residual is measured against a reference spectrum built from the surrounding disk, and \citet{Currie2025} noted that a disk region whose scattered H$\alpha$ profile differs from that average would leave a similar feature with no absorbing gas present. The bound does not apply in that case.

Other processes may contribute. A change in the filling factor of the line-forming region may add to the variation of H$\alpha$. Variable line-of-sight extinction by gas and dust \citep[e.g.,][]{Marleau2022} and time-variable illumination, for example through a change in the opacity between the star and the companion, would also move both optical channels. Reflected flux from a dust clump could vary through shadowing by a misaligned inner disk \citep{Bowler2025}, but we did not detect shadowing features or localized dips in polarized intensity along the position angle of AB~Aur~b or the neighboring $f_1$ arm.

The 2024 November $J$, $H$, and $K_{\rm s}$ magnitudes from the simultaneous CHARIS data differ from the 2018 January values of \citet{Currie2022} by $+0.19 \pm 0.22$, $-0.06 \pm 0.21$, and $-0.20 \pm 0.25$\,mag, and the 2024 spectrum is comparable to the 2018 January and 2020 October spectra of \citet{Currie2022} (Figure~\ref{fig:charis_postprocess}).
The optical flux densities, in contrast, decreased by factors of two to three between 2020 and 2024. This difference suggests that the NIR and optical emission arise from different components, as in the two-component fit to the spectral energy distribution of \citet{Currie2022}, in which a $\approx 2200$\,K component from a dusty atmosphere or a circumplanetary envelope dominates the NIR and a hotter component tracing accretion dominates the optical. The fit describes a single epoch and does not predict how the two components vary, and embedding in the disk may alter the observables.
The NIR result does not distinguish between these explanations for the optical fading but argues against a single scattering component whose illumination changed by the same factor at all wavelengths. We have no NIR photometry from the 2021 epoch, when AB~Aur~b was not detected in the optical.

These observational results are consistent with an accreting object embedded in circumplanetary material that scatters and reprocesses its emission. In accretion-shock models the H$\alpha$ line forms at the planetary surface \citep[e.g.,][]{Aoyama2021, Marleau2022}. AB~Aur~b is instead spatially resolved, with similar sizes in the optical and NIR images of \citet{Currie2022}, so the extent of the source would come from the surrounding material. Its low polarization (Section~\ref{sec:abaurb_pdi_limits}) is also consistent with this picture.

\subsubsection{\texorpdfstring{H$\alpha$ Polarization at AB~Aur~b}{Ha Polarization at AB Aur b}}
\label{sec:abaurb_pdi_limits}

We adopted the position of AB~Aur~b measured in the VAMPIRES ADI images (Section~\ref{sec:adi_results}). No discrete polarized source was detected there above $5\sigma$ in the calibrated PDI frames. Table~\ref{tab:abaurb_pdi_limits} lists the $5\sigma$ limits. We quote the signed $Q_\phi$ values and not the polarized intensity, because $PI$ is positive definite and biased at low SNR.

The $Q_\phi$ flux within $45$~mas of AB~Aur~b exceeds the mean of the other apertures at the same separation by $2.7$ and $3.5$ times their scatter in H$\alpha$ and H$\alpha$\_cont, so polarized light is present at this position. Its shape, however, is not confirmed. In the post-ADI images AB~Aur~b is a distinct source (Figure~\ref{fig:vamp_postprocess}), whereas in $Q_\phi$ no source with a recognizable shape is visible (Figure~\ref{fig:vamp_pdi_results}). The disk shows comparable $Q_\phi$ fluxes at other position angles, and the polarization vectors are azimuthal with respect to the star, as in the rest of the disk (Section~\ref{sec:disk_variability}). Scattered light of the protoplanetary disk can therefore explain the signal, and we use it only as an upper limit. Measured within $45$~mas, with the background next to it taken as in Section~\ref{sec:adi_results}, the polarization of AB~Aur~b is below $24\%$ (measured value plus $3\sigma$, both filters combined). The polarization of $f_1$, a distinct structure in $Q_\phi$, is $30\% \pm 9\%$ in H$\alpha$ within the aperture of Section~\ref{sec:adi_results}, so the limit does not show whether AB~Aur~b is less polarized than $f_1$.

This limit constrains the origin of the H$\alpha$ flux of AB~Aur~b only weakly. As a simple test, we calculated single scattering of unpolarized starlight at $656$~nm by homogeneous spheres with the Mie-scattering code \texttt{miepython} \citep{miepython}. We adopted refractive indices of $1.69+0.03i$ for astronomical silicate \citep{Draine2003b} and $1.56+0.16i$ for a mixture of $60\%$ silicate, $15\%$ amorphous carbon and $25\%$ vacuum by volume \citep[Bruggeman rule;][]{Woitke2016}, and scattering angles of $55^\circ$--$65^\circ$, which correspond to material up to $10^\circ$ above the midplane of a disk with $i = 30^\circ$ and ${\rm PA}_{\rm disk,maj} = 60^\circ$ \citep{Boccaletti2020} that scatters forward on its southeastern side \citep{Dykes2024}. Grains of $0.1\,\mu$m in radius, with which \citet{Zhou2023} reproduced the UV-optical spectral energy distribution of AB~Aur~b, polarize the light by $45\%$--$65\%$, so starlight scattered by such grains can supply at most about half of the flux. Size distributions $\propto a^{-3.5}$ with radii $a$ from $0.05\,\mu$m to a maximum of $1$--$10\,\mu$m give $20\%$--$30\%$ for the mixture and about $5\%$ for the silicate, and the disks of HD~142527 and HD~169142 show $17\%$--$28\%$ at visible wavelengths \citep{Hunziker2021, Tschudi2021}. With these lower values, scattered starlight could supply most or all of the flux.

H$\alpha$ emitted by an accreting object would also be nearly unpolarized, either directly or after repeated scattering in optically thick material such as a circumplanetary envelope \citep[e.g.,][]{Ma2022}. Photons scattered once by the dust around AB~Aur~b would give vectors centered on AB~Aur~b, which we did not find. The polarization therefore does not discriminate between these origins. Separating them requires polarimetry that resolves AB~Aur~b from the disk and radiative-transfer models that also fit the NIR data, in which the polarization at AB~Aur~b is $\lesssim 20\%$ against $30\%$ for the surrounding disk \citep[][see also \citealt{Dykes2024}]{Currie2022}.

\begin{table*}[t]
\centering
\caption{$5\sigma$ polarized-flux limits at the position of AB~Aur~b, measured within the aperture of radius $r_{\rm ap}$.}
\label{tab:abaurb_pdi_limits}
\begin{tabular}{llcc}
\hline\hline
Filter & Model & $Q_{\phi,5\sigma}$ [$\mu$Jy] & Polarized contrast \\
\hline
H$\alpha$ & Point ($r_{\rm ap} = $ $21$\,mas) & $40$ & $6.6\times10^{-6}$ \\
H$\alpha$ & Extended ($r_{\rm ap} = 45$\,mas) & $140$ & $2.3\times10^{-5}$ \\
H$\alpha$\_cont & Point ($r_{\rm ap} = 20$\,mas) & $17$ & $4.8\times10^{-6}$ \\
H$\alpha$\_cont & Extended ($r_{\rm ap} = 45$\,mas) & $55$ & $1.6\times10^{-5}$ \\
\hline\hline
\end{tabular}
\vspace{1ex}
\parbox{\textwidth}{\footnotesize Notes. Five times the standard deviation of the $Q_\phi$ sums in non-overlapping circular apertures at the separation of AB~Aur~b ($r = 0\farcs573$), excluding the aperture centered on it. The aperture radius is the stellar FWHM in the PDI total-intensity image for the point-source model and the HWHM adopted for AB~Aur~b (Section~\ref{sec:contrast_extended}) for the extended model. The limits are fluxes within these apertures, which hold about $25\%$ of the flux of a point source and $21\%$ of that of the extended model.}
\end{table*}

\subsection{Spectral and Polarimetric Behavior of the Disk}
\label{sec:disk_variability}

\begin{figure*}[t]
    \centering
    \includegraphics[width=\linewidth]{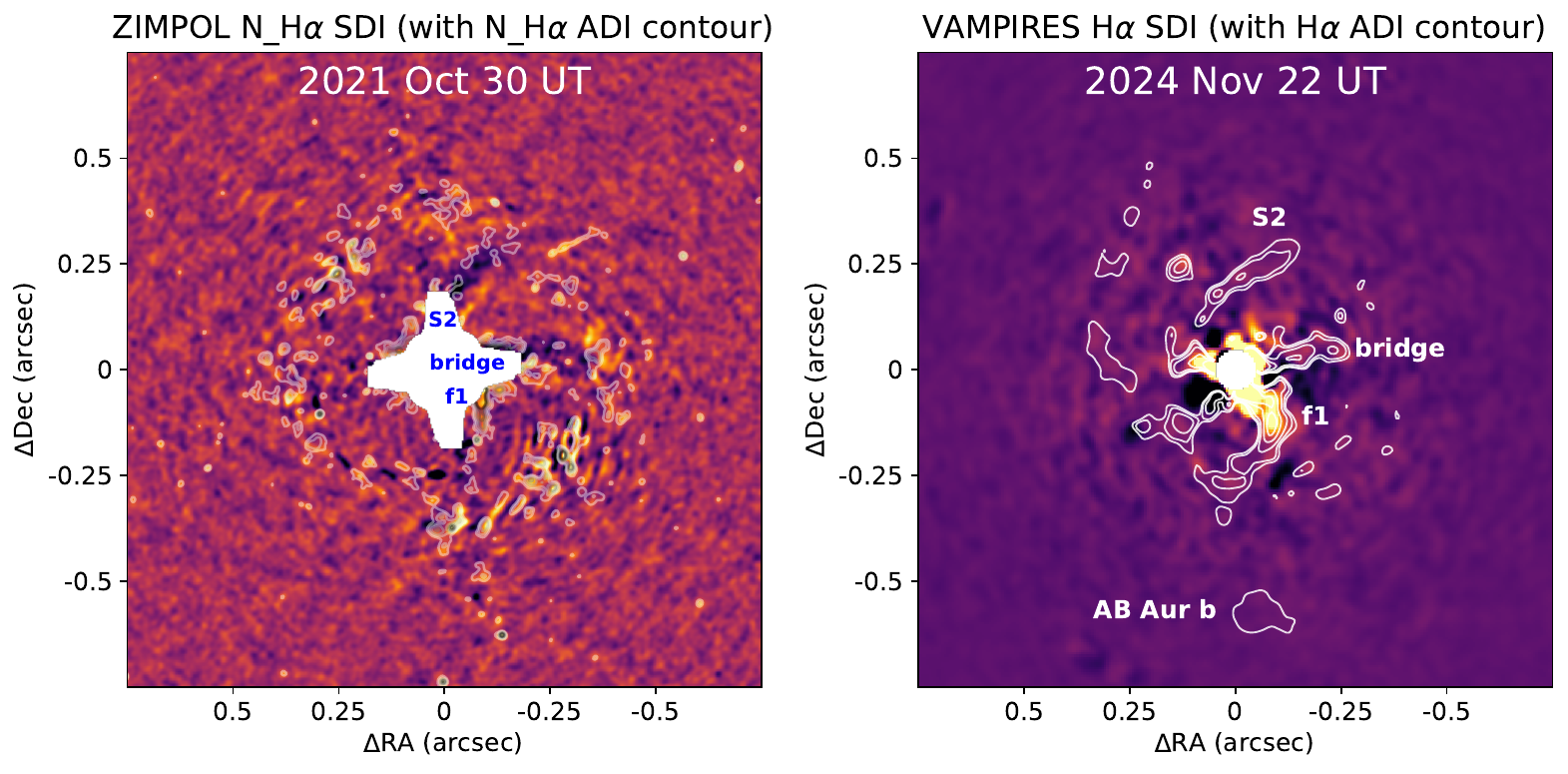}
    \caption{Comparison of the SDI-processed ZIMPOL (left, the SDI image of Figure~\ref{fig:zimpol_postprocess}) and VAMPIRES (right, the SDI image of Figure~\ref{fig:vamp_postprocess}) images, overlaid with the corresponding N\_H$\alpha$ (ZIMPOL) and H$\alpha$ (VAMPIRES) total-intensity contours. The VAMPIRES contours are drawn at $5$, $10$, $20$, $40$ and $60$ times the noise of the post-ADI image at the separation of AB~Aur~b, after smoothing with a Gaussian of $\sigma = 2$~pix.}
    \label{fig:sdi_comp}
\end{figure*}

\begin{figure*}
    \centering
    \includegraphics[width=\linewidth]{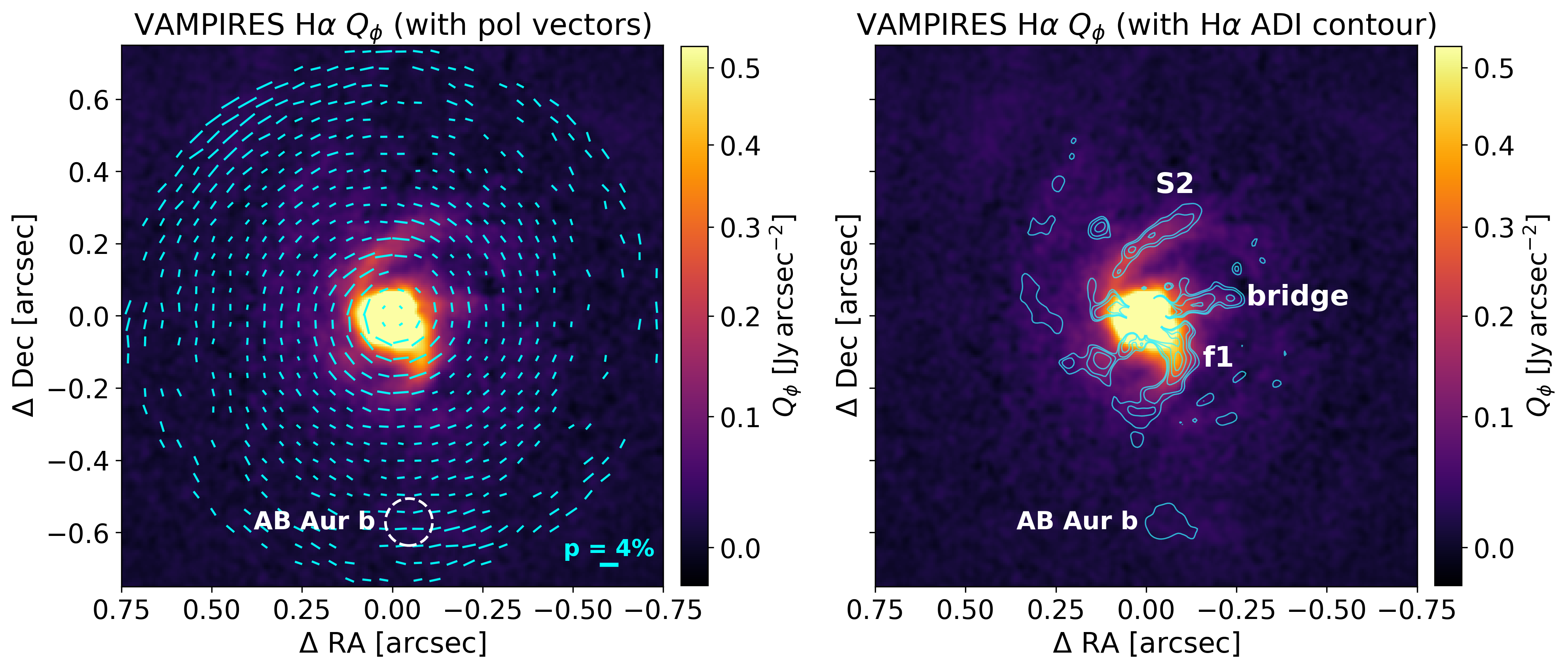}
    \caption{Multi-modal comparison of the AB~Aur disk. (Left) VAMPIRES H$\alpha$ azimuthal Stokes $Q_\phi$ image overlaid with linear polarization angle ($E$-vector) segments (cyan). The vector lengths are scaled to the fractional polarization degree ($p = PI/I$, with a reference $p=4\%$ shown in the lower right). Vectors are plotted for $r = 0\farcs03$--$0\farcs75$ in bins of $47$~mas where $PI$ exceeds $3\sigma$. (Right) Comparison between VAMPIRES H$\alpha$ PDI ($Q_\phi$) and H$\alpha$ ADI contours (cyan). The $Q_\phi$ image is smoothed with a Gaussian of $\sigma = 1.5$~pix. The contours are those of Figure~\ref{fig:sdi_comp}. The dashed circle marks AB~Aur~b.}
    \label{fig:vamp_pdi_discussion}
\end{figure*}

PDI and SDI separate the disk features empirically. In the 2024 VAMPIRES ADI+SDI image (right panel of Figure~\ref{fig:sdi_comp}) only the southern $f_1$ arm retains a likely H$\alpha$ excess near the total-intensity contour peak, while the northern $S_2$ spiral arm and the bridge are strongly suppressed. The $S_2$ ridge and the bridge are detected in polarized scattered light in both filters (Figure~\ref{fig:vamp_pdi_results} and right panel of Figure~\ref{fig:vamp_pdi_discussion}). The $Q_\phi$ detection shows that dust at these positions scatters stellar photons, and the SDI suppression indicates that their band-integrated line-to-continuum ratio is close to the stellar one, as expected if their optical emission is dominated by scattered light.

The H$\alpha$ excess at $f_1$ coincides with the brightest polarized emission at its radius in both filters (Appendix~\ref{sec:ridge_extraction_appendix}). The highest closed ADI total-intensity contour in the southwest lies near the location of the spiral twist reported by \citet{Boccaletti2020}, although ADI over-subtraction at small separations and the steep decline of stellar illumination beyond $r \approx 0\farcs20$ can both bias its apparent location. The excess can arise either from a local density or illumination enhancement that scatters the strong stellar H$\alpha$ line or from in-situ H$\alpha$. Of the three polarized features, the inner part of $f_1$ has the highest SNR per pixel (Table~\ref{tab:spiral_fit_parameters_compact}), which is consistent with a locally enhanced scattering column. The two filters are adjacent in wavelength ($\lambda_{\rm cont}/\lambda_{\mathrm{H}\alpha} = 0.987$), however, and the grains are not expected to raise H$\alpha$ relative to the adjacent continuum, so the radiation illuminating $f_1$ would then have to be line-enhanced.

\citet{Boccaletti2026} reported $F_{\mathrm{H\alpha}} = 8.2\times10^{-15}$\,erg\,s$^{-1}$\,cm$^{-2}$ for $f_1$ in the 2021 ZIMPOL data, within a $36 \times 122$~mas aperture comparable to ours, and discussed both stellar H$\alpha$ scattered by clumps along $S_1$ and a distinct H$\alpha$ emission, noting that applying accretion models to an extended feature is questionable. The 2024 VAMPIRES line fluxes of Section~\ref{sec:adi_results} are of the same order. Because the two filter pairs differ and the ADI throughput of an extended feature depends on its assumed morphology, the comparison does not establish whether $f_1$ varied between the two epochs.

A mismatch in the subtraction baseline is another possibility. The SDI scaling is set by the stellar H$\alpha$/H$\alpha$\_cont measured from the stellar PSF during the sequence, while the light scattered at the radius of $f_1$ left the star earlier by the light-crossing time, a few hours. The stellar ratio changes on longer timescales, falling nominally from $2.42$ in 2020 to $1.73$ at our epoch in the same filter pair (Table~\ref{tab:abaurb_multiepoch} and Appendix~\ref{sec:apply}). Over our own sequence, however, the ratio was stable (Appendix~\ref{sec:uncertainty}), and a baseline mismatch would also affect $S_2$ and the bridge, which lie at similar separations and show no comparable residual. These considerations suggest that part of the H$\alpha$ excess at $f_1$ may be produced in situ.

\begin{figure*}
    \centering
    \includegraphics[width=\linewidth]{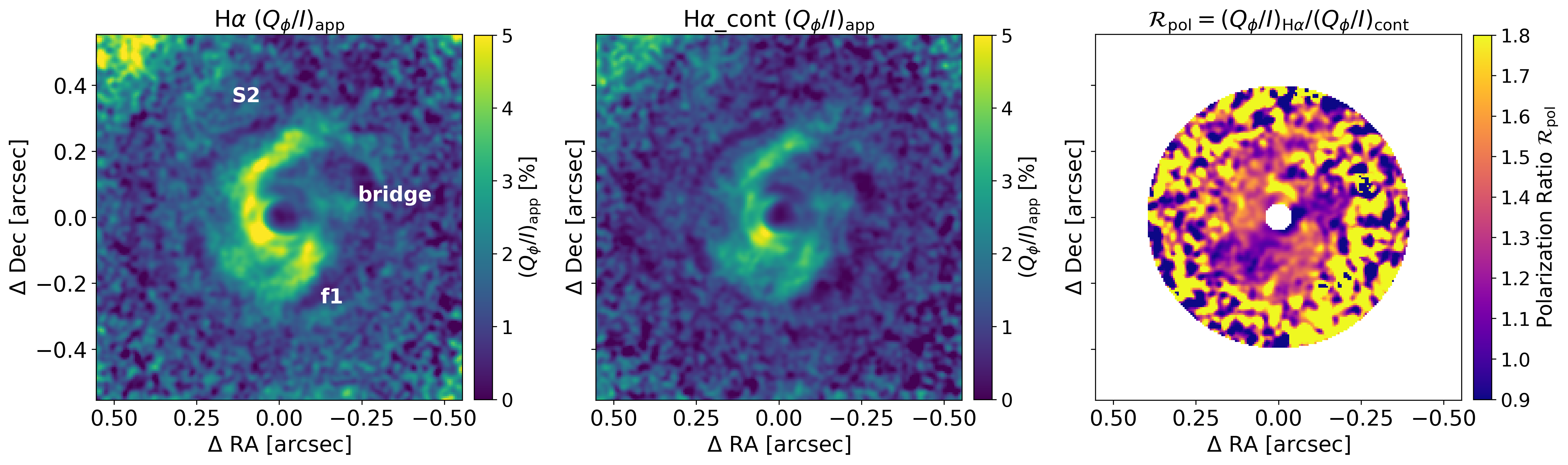}
    \caption{Apparent fractional polarization degree maps and polarization ratio within $r \le 0\farcs55$. 
    (Left) H$\alpha$ apparent polarization degree $(Q_\phi/I)_{\mathrm{app}}$ in percent. 
    (Middle) Continuum apparent polarization degree $(Q_\phi/I)_{\mathrm{app}}$ in percent.
    (Right) Polarization ratio $\mathcal{R}_{\rm pol} = (Q_\phi/I)_{\mathrm{H}\alpha} / (Q_\phi/I)_{\mathrm{cont}}$. The ratio is shown at $r = 0\farcs04$--$0\farcs40$. The $Q_\phi$ and $I$ images are smoothed with a Gaussian of $\sigma = 1.5$~pix.}
    \label{fig:vamp_pdi_polratio}
\end{figure*}

In the 2021 ZIMPOL data (left panel of Figure~\ref{fig:sdi_comp}) $f_1$ is only marginally detected in SDI and $S_2$ shows a negative residual. The two SDI baselines are not equivalent, since the ZIMPOL continuum filter is both broader and farther from the line than the VAMPIRES one (Sections~\ref{sec:subaru} and \ref{sec:zimpol}), and dust scattering color, stellar photospheric absorption features, the epoch-dependent stellar line-to-continuum ratio, and reduction systematics can all shift the subtraction baseline between epochs. Variable shadows, which \citet{Boccaletti2026} attributed to optically thick regions within $\sim 60$\,au of AB~Aur, may also change the illumination of these features between epochs.

The linear polarization angles across the disk form a centrosymmetric pattern centered on the star (left panel of Figure~\ref{fig:vamp_pdi_discussion}), and the disk signal is concentrated in $Q_\phi$ with weak residual $U_\phi$ (Figure~\ref{fig:vamp_pdi_results} and Appendix~\ref{sec:ridge_extraction_appendix}).
The apparent fractional polarization degree, $p = PI/I$, reaches $\sim 2\%$--$6\%$ along the $S_2$ ridge, the bridge and the $f_1$ region ($r \approx 0\farcs10$--$0\farcs30$), and the vectors trace smoothly and tangentially from the outer disk inward. These observables are consistent with a predominantly centrosymmetric, single-scattering-dominated geometry in the disk surface layers.

The ratio of the single-filter apparent polarization degrees (Figure~\ref{fig:vamp_pdi_polratio}), $\mathcal{R}_{\rm pol} \equiv (Q_\phi/I)_{\mathrm{H}\alpha} / (Q_\phi/I)_{\mathrm{cont}}$, exceeds unity over most of the polarized disk, with a median of $1.3$--$1.4$ for outer radii of $0\farcs30$--$0\farcs40$ and thresholds of $0.5\%$--$2\%$ in the continuum degree. The denominator contains the unpolarized stellar halo as well as the disk, so the mapped degrees are apparent values and do not give the degree of individual features. For a stellar polarization up to $1.3\%$ \citep{Ababakr2017, Maiti2026}, the post-hoc core correction (Section~\ref{sec:pdi_reduction}) shifts the median ratio by at most $0.15$ if H$\alpha$ or both channels carry it, and by up to $0.44$ if only the continuum does, which can remove the excess over unity. The polarimetric efficiencies add an uncertainty of $\approx0.1$. Because the two filters are adjacent in wavelength, the ratio is unlikely to trace a property of the grains. The illuminating radiation need not be the same in the two channels, since AB~Aur shows linear polarization across H$\alpha$ \citep[e.g.,][]{Pontefract2000, Harrington2007, Ababakr2017} and scattering of a polarized field can raise $(Q_\phi/I)$ in the line while leaving the grains unchanged. The signature changes from night to night \citep{Harrington2007} and spans below $0.1\%$ to $\sim1.3\%$ between epochs \citep{Ababakr2017, Maiti2026}. The regions where the H$\alpha$ emission and its polarization arise are not settled, and in the HD~100546 disk \citet{Mendigutia2017} found a lower polarization degree in H$\alpha$ than in the continuum, which they attributed to the larger extent of the H$\alpha$-emitting region. Along $f_1$, $\mathcal{R}_{\rm pol}$ is at most marginally above the disk at the same stellocentric radius, which does not separate a locally produced component from scattered light. Velocity-resolved spectroscopy can distinguish the two scenarios.

\subsection{Spiral Morphology}
\label{sec:pdi_discussion}

\begin{figure*}[t]
    \centering
    \includegraphics[width=\linewidth]{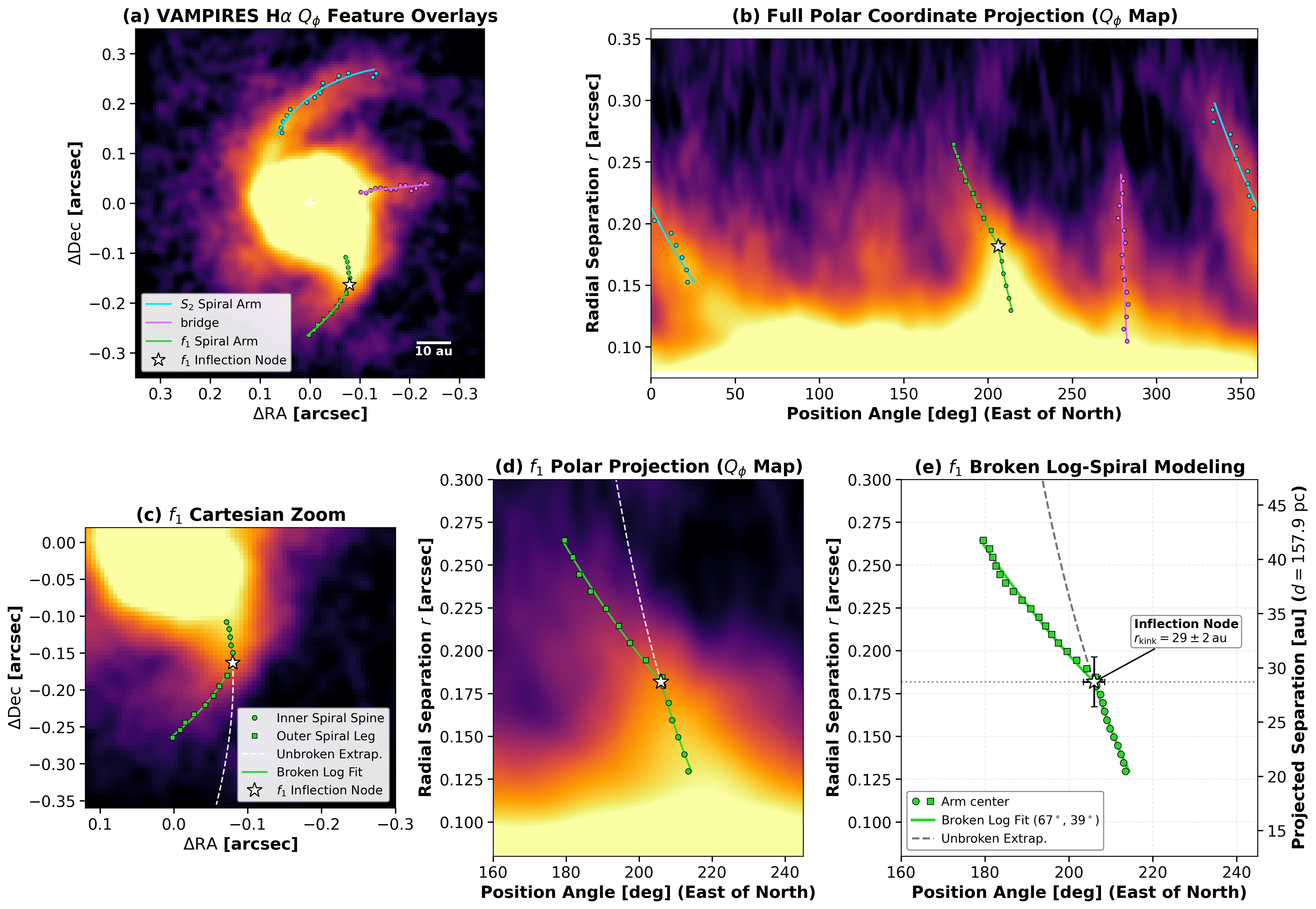}
    \caption{Ridge extraction, spiral model overlays and $f_1$ inflection node analysis from VAMPIRES H$\alpha$ $Q_\phi$. (a) Full-disk Cartesian sky projection showing the ridge points of $S_2$ and the bridge, the arm centers of $f_1$ and the fitted curve for each feature, together with the fitted inflection node (white star).
    (b) Polar projection (${\rm PA}$ versus $r$) of the same three tracks over the $Q_\phi(r, \mathrm{PA})$ brightness map. (c) Cartesian zoom on the southern region, separating the robust inner $f_1$ spine (circles) from the lower-significance outer points (squares), and comparing the broken logarithmic model (green) with an unbroken inner-spiral extrapolation (dashed). (d) Polar projection of the same region. (e) Polar deflection plot, showing the arm centers (from both filters) and the pitch angle change at the fitted inflection node, $r_{\rm kink} = 29 \pm 2$\,au ($0\farcs182$). The arm centers were not used in the fit.
    The images in panels (a)--(d) are smoothed with a Gaussian of $\sigma = 1.5$~pix for display and shown with an asinh stretch, and the ridge points and arm centers were extracted as described in Appendix~\ref{sec:ridge_extraction_appendix}.}
    \label{fig:vamp_pdi_spirals}
\end{figure*}

The pitch angle of the eastern CO spiral of AB~Aur becomes large near $30$\,au \citep{Tang2017}, and the NIR spiral $S_1$ shows a twist at a similar separation \citep{Boccaletti2020}. We therefore described the polarized $f_1$ arm with a logarithmic spiral that changes pitch angle at an inflection node (Figure~\ref{fig:vamp_pdi_spirals}), and fitted it directly to the $Q_\phi$ images of both filters (Appendix~\ref{sec:spiral_fitting_appendix}). The sky-plane pitch angle is $\psi_{\rm in,sky} = 67^\circ \pm 6^\circ$ along the inner $f_1$ spine, which is traced over $r = 0\farcs130$--$0\farcs182$. The fitted inflection node lies at $r_{\rm kink,sky} = 0\farcs18 \pm 0\farcs01$ ($29 \pm 2$\,au, or $29$--$30$\,au after deprojection) and ${\rm PA} = 206^\circ \pm 3^\circ$. Beyond the node the arm flattens to $\psi_{\rm out,sky} = 39^\circ \pm 4^\circ$ and was traced to $0\farcs268$.
Table~\ref{tab:spiral_fit_parameters_compact} summarizes the fitted parameters.
The bend is detected in both filters, with a change of pitch angle of $28^\circ$ at the node (Appendix~\ref{sec:spiral_fitting_appendix}). Separate fits to the two filters give pitch angles that agree within $2^\circ$. As the SNR beyond the node is low, the broken description does not establish that the two branches form a single arm. \citet{Boccaletti2026} noted that $S_1$ deviates strongly from an Archimedean spiral in the vicinity of $f_1$ but did not parameterize that deviation. Our broken logarithmic model expresses it as a change of pitch angle at a defined radius, measured within a single epoch.

The bridge, fitted with the same logarithmic spiral form for uniformity, has a pitch angle of $86^\circ \pm 9^\circ$, consistent with radial. We therefore treat it as a broad, nearly radial filament and not as a spiral arm.

\begin{table*}[t]
\centering
\caption{Summary of the VAMPIRES H$\alpha$ $Q_\phi$ spiral morphology.}
\label{tab:spiral_fit_parameters_compact}
\begin{tabular}{lccccccc}
\hline\hline
Feature & $r$ Span [au] & PA Span & Model & $\psi_{\rm sky}$ & $\psi_{\rm disk}$ & SNR per Pixel & Combined SNR \\
\hline
$f_1$ inner spine & $20.5$--$28.7$ & $214^\circ \to 206^\circ$ & Broken log-spiral, inner branch &
$67^\circ \pm 6^\circ$ & $66^\circ$ & $5.5$ & $10$ \\
$f_1$ outer leg & $28.7$--$42.3$ & $206^\circ \to 178^\circ$ & Broken log-spiral, outer branch &
$39^\circ \pm 4^\circ$ & $43^\circ$ & $2.8$ & $8$ \\
$S_2$ & $24.1$--$47.0$ & $26^\circ \to 334^\circ$ & Log-spiral & $37^\circ \pm 3^\circ$ & $42^\circ$ & $3.7$ & $14$ \\
Bridge & $16.5$--$37.8$ & $282^\circ \to 279^\circ$ & Log-spiral & $86^\circ \pm 9^\circ$ & $86^\circ$ & $2.6$ & $7$ \\
\hline\hline
\end{tabular}
\vspace{1ex}
\parbox{\textwidth}{\footnotesize Notes. Disk-frame pitch angles are deprojected assuming $i = 30^\circ$ and ${\rm PA}_{\rm disk,maj} = 60\fdg0$ \citep{Boccaletti2020}, the upper ends of the ranges $i = 20^\circ$--$30^\circ$ and ${\rm PA}_{\rm disk,maj} = 55^\circ$--$60^\circ$ considered in Appendix~\ref{sec:spiral_fitting_appendix}, with $d = 157.9 \pm 0.4$\,pc \citep{2026arXiv261203167H}.
The PA span runs from the inner to the outer end. $f_1$ was fitted in the images of both filters, and $S_2$ and the bridge from their ridges. Uncertainties are $1\sigma$ (Appendix~\ref{sec:spiral_fitting_appendix}). The SNR per pixel is the median along the feature.
The combined SNR is defined in Appendix~\ref{sec:ridge_extraction_appendix} and is evaluated separately for the two $f_1$ branches.}
\end{table*}

Both $f_1$ branches are more open than a tightly wound linear density wave, whose pitch angle is of order the disk aspect ratio and would be $\lesssim 11^\circ$ for $h/r \lesssim 0.2$, so the arm does not become tightly wound beyond the node. The pitch angle of such a wave increases toward its perturber, but $\psi_{\rm in}$ is still larger than expected for a wave launched at the node. \citet{Tang2017} met the same difficulty with the eastern CO spiral, whose fit with a planet near $28$\,au required a larger aspect ratio ($h/r = 0.4$) than expected for the disk.
The node lies in the region of the twist of \citet{Boccaletti2020} and of the companion that \citet{Tang2017} proposed at $r \approx 30$\,au. The node also lies near the H$\alpha$ excess that $f_1$ retains after SDI (Section~\ref{sec:disk_variability}). The change of pitch angle may therefore indicate a perturber near the node. \citet{Zhu2022} found that a single eccentric perturber launches multiple arms whose pitch angle can vary significantly along one arm, and identified unusually large pitch angles as one of the resulting signatures, so a change of this kind can also occur within a single arm. Alternatively, the two branches may not belong to the same structure. \citet{Boccaletti2026} described $f_1$ as merging the inward extremity of $S_1$ with the edge of the inner disk. The inner spine may then follow that edge out to the node, where the trace would pass into the arm proper.

Within a single epoch, the polarized $f_1$ arm thus changes pitch angle at $\approx 29$\,au in both filters. Whether the inner spine and the outer leg form one arm can be tested through their pattern speeds in a second polarimetric epoch. More than one body may shape the spirals within $\sim 60$\,au, possibly on eccentric orbits \citep{Boccaletti2026}. AB~Aur~b lies at $\approx 93$\,au in projection, far outside $f_1$, and the rotation of $S_2$ does not exclude a dynamical link with AB~Aur~b \citep{Boccaletti2026}.

\section{Summary and Conclusions} \label{sec:conclusions}

We observed AB~Aur on 2024 November~22 with Subaru/SCExAO+VAMPIRES in simultaneous narrowband H$\alpha$ and adjacent-continuum filters combined with the polarimetric mode, and with simultaneous CHARIS NIR imaging, and we re-reduced the archival 2021 VLT/SPHERE/ZIMPOL H$\alpha$ data with the supports of the Lyot mask masked.

\begin{enumerate}

\item AB~Aur~b was detected in total intensity in both optical channels, at SNR $= 10.3$ in H$\alpha$ and $9.5$ in the continuum. It is extended, as in earlier images, with no sign of a large change in its shape. The simultaneous CHARIS NIR data detected the companion at SNR $\sim 16$, with $J$, $H$, and $K_{\rm s}$ magnitudes consistent with earlier measurements \citep{Currie2022}. In polarized light its shape is not confirmed, and scattered light of the surrounding disk can explain the signal at its position. Its polarization is below $24\%$, which does not identify the origin of the H$\alpha$ emission.

\item AB~Aur~b shows signs of variability in the optical. Between the VAMPIRES epochs of 2020 October and 2024 November it faded by factors of $3.0 \pm 0.8$ in H$\alpha$ and $2.2 \pm 0.9$ in the continuum, against $2.1$ and $1.5$ for the star. In 2021 October it was not detected with ZIMPOL, and its continuum was at least $2.9$ times fainter than in the other two epochs. Starlight scattered by dust with unchanging geometry and illumination would have varied with the star, and the variation of AB~Aur~b extends the host-decoupled behavior found across the HST epochs of \citet{Bowler2025} to the adjacent continuum and to a baseline of four years. Like the H$\alpha$ variability of the HST epochs, it is a potential signature of a variable accretion rate. The variability is consistent with an accreting object embedded in circumplanetary material, which scatters and reprocesses the emission and gives the source its resolved extent. The NIR brightness of the companion did not change significantly, which suggests that the NIR and optical emission trace different components. Changes in the accretion luminosity, in the extinction toward the emitting region, or in the illumination could cause the variability, and the current data cannot distinguish between them.

\item Our reduction of the 2021 ZIMPOL H$\alpha$ data, the same data set used by \citet{Boccaletti2026}, does not detect AB~Aur~b. Forward modeling with an extended source of $\mathrm{FWHM} = 90$\,mas injected at the companion position shows that the companion would have been recovered had it kept its 2020 contrast or its 2020 flux density. The non-detection indicates that the companion was fainter in 2021 than at discovery, unless its light is much more extended than this model.

\item Polarized scattered light from the disk is detected in both filters with centrosymmetric tangential polarization vectors and weak residual $U_\phi$. The roots of the spirals are detected where total-intensity ADI over-subtracts them, because PDI does not suffer from ADI self-subtraction. The inner $f_1$ spine is traced over $20.5$--$28.7$\,au with a sky pitch angle $\psi_{\rm in,sky} = $ $67^\circ \pm 6^\circ$, terminating at an inflection node at $29 \pm 2$\,au in the same region as the spiral twist reported by \citet{Boccaletti2020}. Beyond the node a lower-surface-brightness outer leg is traced to $42.3$\,au with a flatter pitch angle, $\psi_{\rm out,sky} = $ $39^\circ \pm 4^\circ$.
The change of pitch angle at the node may indicate a perturber there.
A second epoch of polarimetry would measure the pattern speed of the inner $f_1$ spine and test whether the outer leg shares it.

\item Comparing PDI with ADI+SDI on the same data set separates the disk features. $S_2$ and the bridge are detected in $Q_\phi$ in both filters and are strongly suppressed in SDI, as expected if they are circumstellar dust scattering the stellar photospheric and line emission. Only $f_1$ retains a likely H$\alpha$ excess after SDI. The excess coincides with the brightest polarized emission at its radius in both filters and can arise from a local density or illumination enhancement that scatters the stellar H$\alpha$ line or from in-situ H$\alpha$. $S_2$ and the bridge lie at similar separations with no comparable excess, and the stellar line-to-continuum ratio was stable across our sequence, which together suggest that the excess is local to $f_1$ and may include an in-situ component. Velocity-resolved spectroscopy can test for it.

\end{enumerate}

\section*{Disclosure}
The authors declare the use of generative AI. Following the GAIDeT taxonomy \citep{Suchikova2026}, the following tasks were delegated to generative AI tools under full human supervision. These tasks were code drafting for the VAMPIRES data (the photon counting, the correction for the nonlinearity of the detectors at low light levels, the absolute photometric calibration, the extended-source contrast curves, the instrumental polarization correction and polarization-angle optimization, and the ridge extraction and spiral fitting), for the masking of the Lyot-mask supports in the archival SPHERE/ZIMPOL data sets, and for the Mie scattering calculation, code drafting and refinement of figures from author-supplied data, and review of the manuscript text. The tools used were Claude Code and Cowork (Anthropic, with Opus~5, Opus~5.5, Opus~5.6, Fable~5 and Fable~5.1), Gemini (Google, Flash~3.7), and Sakana AI (fugu ultra). All text, figures, numerical results and references were checked by the authors, who take full responsibility for the final manuscript.

\section*{Acknowledgments}

The authors would like to thank the anonymous referee for their constructive comments and suggestions to improve the quality of the paper.
The authors are grateful to Christian Ginski for sharing the updated measurements of the true-north correction angles for the ZIMPOL cameras and to Anthony Boccaletti for helpful discussions on the calibration of the ZIMPOL data.

This research is based on data collected at the Subaru Telescope, which is operated by the National Astronomical Observatory of Japan. Data analysis was in part carried out on the Multi-wavelength Data Analysis System operated by the Astronomy Data Center (ADC), National Astronomical Observatory of Japan.
The development of SCExAO is supported by the Japan Society for the Promotion of Science (Grant-in-Aid for Research \#23340051, \#26220704, \#23103002, \#19H00703, \#19H00695 and \#21H04998), the Subaru Telescope, the National Astronomical Observatory of Japan, the Astrobiology Center of the National Institutes of Natural Sciences, Japan, the Mt Cuba Foundation and the Heising-Simons Foundation.
CHARIS was built at Princeton University under a Grant-in-Aid for Scientific Research on Innovative Areas from MEXT of the Japanese government (\# 23103002) and was developed under support from the Grant-in-Aid for Scientific Research on Innovative Areas \#2302. 
SCExAO’s adaptive optics loops and high-speed data acquisition are handled by the CACAO package, which is supported by NSF award 2410616.
The development of AO3k is supported by the Japan Society for the Promotion of Science (Grant-in-Aid for Research \#19H00695 and \#21H04998), the Subaru Telescope, the National Astronomical Observatory of Japan and the Astrobiology Center of the National Institutes of Natural Sciences, Japan.
The authors wish to recognize and acknowledge the very significant cultural role and reverence that the summit of Maunakea has always had within the indigenous Hawaiian community.  We are most fortunate to have the opportunity to conduct observations from this mountain. Part of this research is based on observations collected at the European Southern Observatory under ESO programme 108.227A.005.

This work has made use of data from the European Space Agency (ESA) mission {\it Gaia} (\url{https://www.cosmos.esa.int/gaia}), processed by the {\it Gaia} Data Processing and Analysis Consortium (DPAC, \url{https://www.cosmos.esa.int/web/gaia/dpac/consortium}). Funding for the DPAC has been provided by national institutions, in particular the institutions participating in the {\it Gaia} Multilateral Agreement.
This research has made use of NASA's Astrophysics Data System Bibliographic Services.
This research has made use of the SIMBAD database, operated at CDS, Strasbourg, France.

\facility{the Subaru Telescope (SCExAO, AO3k, VAMPIRES, and CHARIS), the Very Large Telescope (UT3, SPHERE/ZIMPOL).}
\software{\texttt{astropy} \citep{astropy:2013,astropy:2018,astropy:2022}, \texttt{matplotlib} \citep{Matplotlib}, \texttt{miepython} \citep{miepython}, \texttt{numpy} \citep{numpy}, \texttt{pandas} \citep{pandas}, \texttt{photutils} \citep{astropy_photutils_3_0_0}, \texttt{scipy} \citep{scipy}, \texttt{synphot} \citep{synphot}, \texttt{pyKLIP} \citep{pyklip}, VAMPIRES DPP \citep{Lucas2024}, CHARIS DRP \citep{Brandt2017}, CHARIS DPP \citep{Currie2022}, \texttt{EsoRex} \citep{esorex}.}

\appendix

\section{Photon Counting and Detector Response at Low Light Levels}
\label{sec:lowlight_appendix}

\subsection{\texorpdfstring{Photon Counting}{Photon Counting}}
\label{sec:photon_counting}

The read noise of the VAMPIRES detectors in the slow readout mode, $\approx0.25$\,e$^-$ \citep{Lucas2024}, is low enough to distinguish single photoelectrons \citep{Starkey2016}, and counting them instead of averaging the signal removes most of the read noise \citep[e.g.,][]{Basden2003, Harpsoe2012}. We processed the $0.2$~s exposures of AB~Aur as follows.

\begin{enumerate}
    \item We divided the background-subtracted signal by $7.88$\,ADU, the distance between the photoelectron peaks that we measured in the histogram of the pixel values at low signals, which gives the signal $x$ in photoelectrons. Bright pixels have more ADU per photoelectron, which is corrected in Appendix~\ref{sec:detector_response}. The conversion factor in the header corresponds to $9.5$\,ADU and was not used here.
    \item We assigned the integer part of $x + 0.34$ to each pixel and, at more than $30$~pix from the star, limited it to $\lambda + 6\sqrt{\lambda} + 3$, where $\lambda$ is the azimuthal mean of the signal at the separation of the pixel.
    \item We subtracted the mean number of false counts of each pixel, $\lambda_{\rm f}$, measured in $1590$ sky and dark exposures per camera.
    \item We averaged the registered exposures with the weights $\lambda/(\lambda+\lambda_{\rm f})$ and restored the photoelectrons that the read noise moves below the threshold by solving $\lambda' = n + 0.068\,(1-e^{-\lambda'})$ for the corrected signal $\lambda'$, where $n$ is the averaged count.
\end{enumerate}

The factor $0.068$ was determined with point and extended sources added to the raw exposures as Poisson-distributed photoelectrons. With it, their fluxes agree within $2\%$ with those obtained with a mean, and their polarization is unchanged.

\subsection{\texorpdfstring{Detector Response}{Detector Response}}
\label{sec:detector_response}

The response of the VAMPIRES detectors is not linear at low signals \citep{Lucas2024}, where detectors of this type record a smaller fraction of the light \citep{Strakhov2023, Azam2026}. A laboratory calibration of the slow readout mode, which is needed to confirm our correction, is not available yet. We therefore estimated the average response of each camera mainly from data of the same night. We described the recorded fraction of $N$ incident photoelectrons per pixel and exposure with
\begin{equation}
f(N) = 1 - \frac{1 - f_0}{1 + (N/N_0)^{\gamma}} ,
\label{eq:response}
\end{equation}
and fitted $f_0$ and $N_0$ for each camera and a common $\gamma$ to six constraints. These are (1) the polarization signal and (2) the H$\alpha$/H$\alpha$\_cont count ratio in the halos of AB~Aur and the standard stars relative to their cores, (3) the count rates of HD~43384 in exposures of $0.047$ and $0.2$~s, (4) the fraction of the light of AB~Aur recorded in the halo when a change of the AO correction moves it there from the core, (5) the signal of the average pixel relative to that of the most responsive pixels, and (6) the response that \citet{Azam2026} measured in ADU for another camera of the same type, which corresponds to $f = 0.97$ and $1.00$ at $N = 34$ and $110$ after the increase of the ADU per photoelectron with the signal is removed. The fit gives $f_0 = 0.32$ and $0.43$, $N_0 = 4.4$ and $5.2$ (cameras 1 and 2) and $\gamma = 1.18$.

A faint source on the stellar halo is recorded with the local slope $g = d(fN)/dN$, which is $0.40$ in H$\alpha$ and $0.41$ in H$\alpha$\_cont at AB~Aur~b ($N \approx 0.2$), so we divided the fluxes in the images by $g$. We multiplied the flux of the star by $h$, the ratio of the incident photoelectrons to the recorded signal in the aperture used for the normalization, which is $0.97$ in H$\alpha$ and $0.96$ in H$\alpha$\_cont within $65$~mas. This ratio includes the ADU per photoelectron of bright pixels, which increase to $8.5$ at $\approx200$ photoelectrons, measured with the photoelectron peaks, and are $8.9$ above $\approx250$ photoelectrons, measured with the photon noise of the stellar core at spatial frequencies beyond the cutoff of the telescope. The contrast of AB~Aur~b therefore increases by a factor of $1/(gh) = 2.6$ in H$\alpha$ and $2.5$ in H$\alpha$\_cont. For the flux densities we also applied $h$ to HD~31233, and we divided the degrees of polarization relative to the halo (Section~\ref{sec:disk_variability}) by $d\ln(fN)/d\ln N$. The post-ADI images are shown without this correction, and the polarized images of Figures~\ref{fig:vamp_pdi_results} and \ref{fig:vamp_pdi_discussion} with it.

Applying the inverse of Equation~(\ref{eq:response}) to every image before the PSF subtraction gives consistent contrasts of AB~Aur~b. As an independent test, the flux of the satellite spots relative to the star, which should be constant, ranges from $0.48\%$ to $0.71\%$ in the recorded data and from $0.79\%$ to $0.94\%$ after the correction. We adopted an uncertainty of $17\%$ for the factor of AB~Aur~b, the standard error of the values obtained when constraints (1)--(5) are used one at a time together with (6).

At the time of writing, simplified versions of the photon counting and of the correction for the detector response are available in a pull request to the VAMPIRES DPP.\footnote{\url{https://github.com/scexao-org/vampires_dpp/pull/16}}

\section{Additional Photometric Calibration of VAMPIRES \texorpdfstring{H$\alpha$}{Ha} data} \label{sec:photcal_appendix}

\subsection{VAMPIRES DPP Calibration and Its Failure for AB~Aur}
\label{sec:dpp}

The VAMPIRES DPP (\texttt{dpp\_version} 0.14.10, \texttt{source = "pickles"}) scales a \citet{Pickles1998} spectrum of the configured spectral type to a catalog magnitude, computes its in-band flux density $F_{\rm ref}$ through the VAMPIRES filter curve with \texttt{synphot}, and divides it by the count rate of the PSF. The saved cubes are in Jy\,arcsec$^{-2}$ with the resulting conversion factor $C_{\rm fd}$. The VAMPIRES DPP also provides static zero points, $C_{\rm zp}(X) = \mathtt{CALIB\_FAC} \times 10^{\,0.4kX}$ at airmass $X$, with $\mathtt{CALIB\_FAC} = 3.64\times10^{-5}$ and $1.57\times10^{-5}$\,Jy/(e$^-$\,s$^{-1}$) and extinction coefficients $k = 0.06653$ and $0.06219$\,mag\,airmass$^{-1}$ in H$\alpha$ and H$\alpha$\_cont.

For AB~Aur this model-based calibration is unreliable in both filters, because the A0V model includes photospheric H$\alpha$ absorption while the star shows strong H$\alpha$ emission, and because its continuum at our epoch was well below the fixed $V = 7.077$ assumed by the VAMPIRES DPP (Table~\ref{tab:results}). The absolute scale is therefore anchored to HD~31233, observed within the AB~Aur sequence and processed with the same settings.

\subsection{Transfer from HD~31233}
\label{sec:apply}

The count rates of HD~31233 relative to its K0V model agree between the two filters to within $4.2\%$, so the model color, the filter curves and the photometry are consistent at the few-percent level.
We therefore adopt the same-night transfer and use the static zero points as a cross-check.

We converted the cubes back to count rates with the $C_{\rm fd}$ of each pre-ADI image and measured the count rate $f$ of each star within $170$~pix, with the background at $180$--$200$~pix. The conversion factor in the header, used for these count rates, cancels in the ratio of the two stars. For each camera and filter we averaged $f$ over the $338$ AB~Aur images selected as in the contrast analysis (mean airmass $X = 1.104$) and over $102$ images of HD~31233 ($X = 1.060$). The flux density of AB~Aur in a camera is $F_\star = F_{\rm ref}\,(f_{\rm AB\,Aur}/f_{\rm HD\,31233}) \times 10^{\,0.4k\Delta X}$ with $\Delta X = 0.044$ and $F_{\rm ref} = 5.91$ and $6.29$\,Jy for HD~31233 in H$\alpha$ and H$\alpha$\_cont. We used the mean of the two cameras (Table~\ref{tab:results}), multiplied by $1.04$ in H$\alpha$ and $1.09$ in H$\alpha$\_cont to correct for the detector response (Appendix~\ref{sec:lowlight_appendix}), which affects the faint halo and hardly the core of the star.

The H$\alpha$ flux density of AB~Aur differs between the two cameras, whereas the H$\alpha$\_cont values agree within $1\%$. The ratio of the two cameras in H$\alpha$ agrees within $10\%$ among the three standard stars, so the H$\alpha$ passbands of the two cameras transmit the stellar emission line differently. The contrasts are not affected, because the star and its surroundings are measured in the same images.

\begin{table}[t]
\centering
\caption{AB~Aur stellar in-band fluxes at the 2024 November~22 epoch.}
\label{tab:results}
\begin{tabular}{lcc}
\toprule
 & H$\alpha$ & H$\alpha$\_cont \\
\midrule
Count rate $f_{\rm AB\,Aur}$, mean of the two cameras [e$^-$/s] & $1.556\times10^{5}$ & $1.696\times10^{5}$ \\
$F_\star$ (same-night transfer, camera 1) [Jy] & $6.93$ & $3.21$ \\
$F_\star$ (same-night transfer, camera 2) [Jy] & $4.69$ & $3.24$ \\
$F_\star$ (same-night transfer, mean) [Jy] & $5.81$ & $3.22$ \\
$F_\star$ (corrected for the detector response, adopted) [Jy] & $6.05$ & $3.50$ \\
$F_\star$ (static zero points, cross-check) [Jy] & $6.06$ & $2.84$ \\
$F_\star$ (model-applied, reference) [Jy] & $2.95$ & $4.55$ \\
\midrule
$F_\star^{\mathrm{H\alpha}}/F_\star^{\mathrm{H\alpha\_cont}}$ (adopted) & \multicolumn{2}{c}{1.73} \\
\bottomrule
\end{tabular}
\end{table}

\subsection{Uncertainties}
\label{sec:uncertainty}

The method systematic, the difference between the same-night transfer and the static zero points \citep{Lucas2024}, is $+4.3\%$ in H$\alpha$ and $-12.0\%$ in H$\alpha$\_cont. The K0V model assumed for HD~31233, whose luminosity class would mainly affect the H$\alpha$/continuum color, is validated at the $4\%$ level by the throughput check. The transfer assumes that the throughput at the HD~31233 visit (12:10--12:20~UT) applies to the AB~Aur frames (11:26--14:43~UT). The simultaneous stellar H$\alpha$/H$\alpha$\_cont core ratio, corrected for the camera response and averaged over blocks of $16$ images (one polarimetric cycle), was stable at the $1.6\%$ rms level over the sequence, mostly a smooth rise by $3\%$--$4\%$. Combining the method systematic, the $4\%$ standard-star term, the $1.6\%$ stability term and the uncertainty of the correction for the detector response ($3.1\%$ and $4.5\%$) in quadrature gives systematic uncertainties of $6.8\%$ (H$\alpha$) and $13.5\%$ (H$\alpha$\_cont).

\section{Comparison of the Methods of Combining the Exposures}
\label{sec:coadd_comparison}

\begin{figure*}[t]
    \centering
    \includegraphics[width=\linewidth]{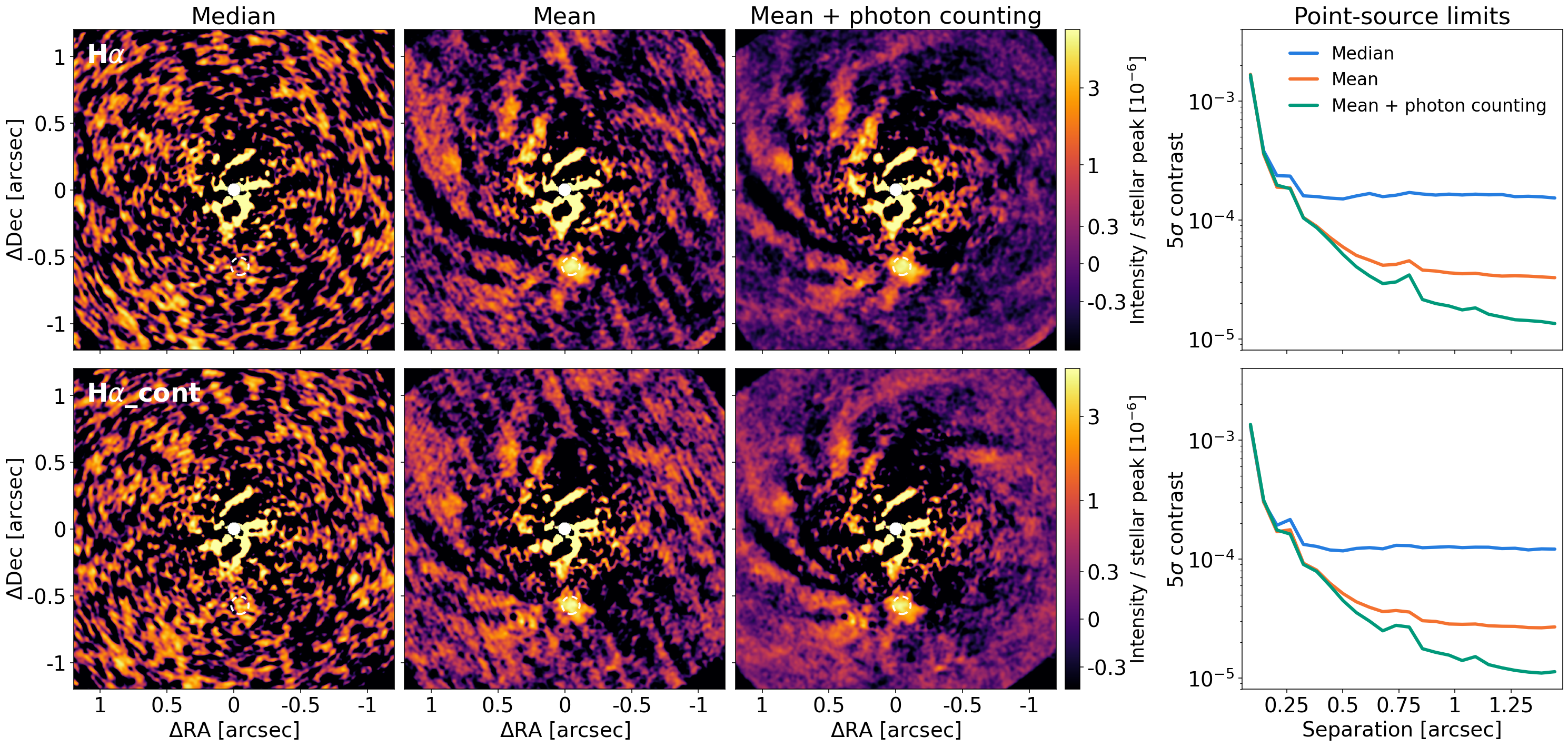}
    \caption{Post-ADI images (KL=5) and $5\sigma$ point-source limits of AB~Aur in H$\alpha$ (top) and H$\alpha$\_cont (bottom) for exposures combined with a median, a mean, and a mean after photon counting. The images are smoothed with a Gaussian of $\sigma = 2$~pix, and those of each filter share the same color scale. The dashed circles mark AB~Aur~b. The limits use the noise with the disk smeared out (Section~\ref{sec:contrast}) and are corrected for the detector response (Appendix~\ref{sec:detector_response}).}
    \label{fig:coadd_comparison}
\end{figure*}

Figure~\ref{fig:coadd_comparison} compares three methods of combining the $0.2$~s exposures for the same frames, derotation angles and KLIP parameters. The first is a median with a single background file, the default of the pipeline. The second is a mean and the third a mean after photon counting (Appendix~\ref{sec:photon_counting}), both with the averaged background. With the median AB~Aur~b is not detected (SNR $<1$ in H$\alpha$ and $<2$ in H$\alpha$\_cont). The mean recovers it at SNR $= 7.0$ and $7.6$ together with the outer spiral arms, and lowers the point-source limits at its separation by a factor of $\approx3$. Photon counting raises the SNR to $10.3$ and $9.5$ and lowers the limits by further factors of $1.3$ at $0\farcs57$ and $2$ at $1\farcs2$. The noise for the SNR and the limits was measured with the disk smeared out (Sections~\ref{sec:adi_results} and \ref{sec:contrast}). The limits for the median include the loss of signal in the combination, measured with artificial sources added to the raw exposures.

\section{KLIP Reductions of the CHARIS Data} \label{sec:charis_klip}

\begin{figure*}
    \centering
    \includegraphics[width=\linewidth]{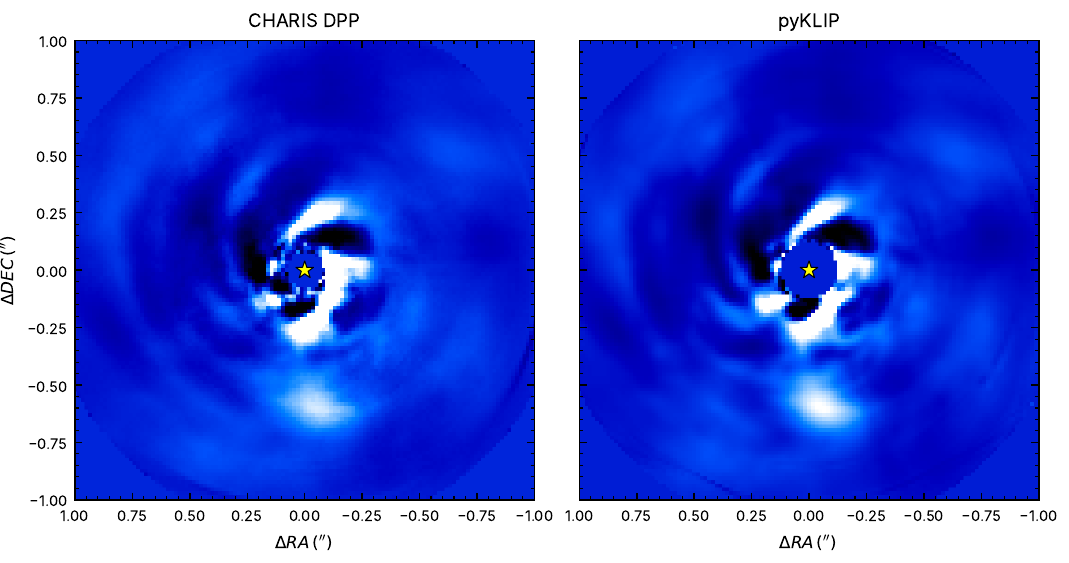}
    \caption{KLIP reductions of the CHARIS data averaged over the 22 wavelength channels (Appendix~\ref{sec:charis_klip}). (Left) CHARIS DPP, KL=1. (Right) \texttt{pyKLIP}, KL=5, with a minimum field rotation of 20\arcdeg.}
    \label{fig:charis_klip}
\end{figure*}

Figure~\ref{fig:charis_klip} shows the CHARIS data reduced with KLIP \citep{Soummer2012} instead of A-LOCI, with the CHARIS DPP and with the CHARIS module of \texttt{pyKLIP} \citep{pyklip, Chen2023}. In both reductions the cubes are registered with the satellite spots and processed with ADI in a single subtraction zone without azimuthal division, and the result is averaged over the 22 wavelength channels. The CHARIS DPP reduction uses KL=1, a rotation gap criterion of 0.75~FWHM, and a zone from 5 to 70~pix (0\farcs{}08--1\farcs{}13). The \texttt{pyKLIP} reduction uses the 170 cubes and the 7.5--70~pix zone of the A-LOCI reduction, KL=5, and a minimum field rotation of 20\arcdeg\ between each frame and its reference frames, with all such frames in the KL basis and the other settings at the \texttt{pyKLIP} defaults. Both images show the disk features in Figure~\ref{fig:charis_postprocess} and AB~Aur~b, detected at SNR~$\approx 9$ (CHARIS DPP) and $\approx 10$ (\texttt{pyKLIP}) on the images convolved with a circular aperture of 3~pix in radius (about the HWHM of AB~Aur~b), with the noise from apertures of the same size at the same separation, AB~Aur~b masked within 12~pix and the spirals included, and with the small-sample correction of \citet{Mawet2014}.

\section{Forward Modeling of AB~Aur~b with the SPHERE/ZIMPOL Data}
\label{sec:zimpol_injection_appendix}

\subsection{Forward Modeling and Extended-source Modeling}

We evaluated the detectability of AB~Aur~b by forward modeling (Section~\ref{sec:zimpol_result}). Following the extended-source model of Section~\ref{sec:contrast_extended}, we modeled AB~Aur~b as a 2D Gaussian with $\mathrm{FWHM} = 90$\,mas ($\mathrm{HWHM} = 45$\,mas $\approx 12.5$\,pix at the ZIMPOL plate scale of $3.6\,\mathrm{mas\,pix^{-1}}$). This Gaussian template was convolved with the off-axis PSF of the flux calibration frame in each filter and scaled to a total flux equal to the injected contrast times the stellar flux within $1\farcs0$ of the same frame, corrected for the detector integration times of the science and flux calibration frames ($15$ and $6$~s).

The synthetic extended source was injected into each of the 49 individual pre-ADI frames at the astrometric location of AB~Aur~b adopted in Section~\ref{sec:zimpol_result} ($r = 0\farcs597$, $\mathrm{PA} = 184\fdg7$), taking into account the per-frame parallactic rotation and the true-north correction applied after ADI. The injected cubes were then processed identically, with the same masking of the supports followed by \texttt{pyKLIP} ADI PSF subtraction using the ZIMPOL pipeline parameters of Section~\ref{sec:zimpol_klip} ($\mathrm{annuli}=1$, $\mathrm{subsections}=1$, $\mathrm{minrot}=3^{\circ}$), with the injection recovery evaluated at the adopted KL=5.

\subsection{Photometric Scenarios}

We investigated three scenarios for the companion and stellar flux states (Table~\ref{tab:zimpol_injection_results}).
\begin{itemize}
    \item In Case~1 (discovery-epoch contrast), the companion contrast is fixed to the 2020 Subaru/VAMPIRES value, the ratio of the companion and stellar flux densities of \citet{Currie2022}.
    \item Case~2 combines the companion flux densities of \citet{Currie2022} ($F_{b,\mathrm{H\alpha}} = 3.01$\,mJy, $F_{b,\mathrm{cont}} = 1.13$\,mJy) with the 2021 stellar flux densities of the ZIMPOL data, assuming that the companion flux density stayed at its 2020 level. \citet{Boccaletti2026} list the stellar band fluxes as $5.78\times10^{-11}$ (N\_H$\alpha$) and $7.10\times10^{-11}$\,erg\,s$^{-1}$\,cm$^{-2}$ (Cnt\_H$\alpha$). Dividing them by the filter equivalent widths of $0.75$ and $3.83$\,nm \citep{Schmid2017} and converting to frequency units gives $F_{\star} = 11.1$ and $2.57$\,Jy.
    \item Case~3 uses the band fluxes that \citet{Boccaletti2026} measured at the position of AB~Aur~b, $8.57\times10^{-16}$ (N\_H$\alpha$) and $8.82\times10^{-16}$\,erg\,s$^{-1}$\,cm$^{-2}$ (Cnt\_H$\alpha$), divided by their stellar band fluxes in the same filters.
\end{itemize}

\begin{table*}[t]
\centering
\caption{Forward modeling results for AB~Aur~b in the archival SPHERE/ZIMPOL data.}
\label{tab:zimpol_injection_results}
\resizebox{0.95\textwidth}{!}{%
\begin{tabular}{lcccccc}
\hline\hline
Scenario & Filter & Injected Contrast & Injected Flux & Recovered Net Flux & Throughput & Recovery SNR \\
 & & $C_{\mathrm{filt}}$ & [$\mathrm{ADU}$] & [$\mathrm{ADU}$] & $\mathcal{T}$ & --- \\
\hline
Case~1 (\citealt{Currie2022}) & N\_H$\alpha$ & $2.40\times 10^{-4}$ & $231.53$ & $18.45$ & $8.0\%$ & 8.3 \\
& Cnt\_H$\alpha$ & $2.17\times 10^{-4}$ & $393.34$ & $35.14$ & $8.9\%$ & 15.6 \\
\hline
Case~2 (companion flux of \citealt{Currie2022}, & N\_H$\alpha$ & $2.72\times 10^{-4}$ & $262.22$ & $20.89$ & $8.0\%$ & 9.4 \\
stellar flux of \citealt{Boccaletti2026}) & Cnt\_H$\alpha$ & $4.39\times 10^{-4}$ & $796.44$ & $71.13$ & $8.9\%$ & 31.6 \\
\hline
Case~3 (\citealt{Boccaletti2026}) & N\_H$\alpha$ & $1.48\times 10^{-5}$ & $14.31$ & $1.14$ & $8.0\%$ & 0.5 \\
& Cnt\_H$\alpha$ & $1.24\times 10^{-5}$ & $22.51$ & $2.01$ & $8.9\%$ & 0.9 \\
\hline
\end{tabular}%
}
\vspace{1ex}
\parbox{\textwidth}{\footnotesize Notes. Injected contrast $C_{\mathrm{filt}}$ is the companion-to-star flux ratio in each filter, relative to the stellar flux within $1\farcs0$. Throughput $\mathcal{T}$ is the post-ADI flux recovered within $r_{\mathrm{ap}} = 45$\,mas relative to the total injected flux.}
\end{table*}

\subsection{Recovery Photometry and Throughput}

The post-ADI signal was measured using circular aperture photometry with radius $r_{\mathrm{ap}} = 45$\,mas centered on AB~Aur~b. The local background noise ($\sigma_{\mathrm{ap}} =$ $2.22$\,ADU in N\_H$\alpha$ and $2.25$\,ADU in Cnt\_H$\alpha$) was determined from 36 non-overlapping reference apertures at the same radial separation ($r = 0\farcs597$), avoiding the inner spirals and the strong deformable-mirror (DM) waffle and control-radius artifacts at $r \lesssim 0\farcs5$ (where the noise rises to $\approx 4$--$17$ and $\approx 7$--$39$\,ADU, respectively). Table~\ref{tab:zimpol_injection_results} summarizes the photometric recovery and SNRs.

As listed in Table~\ref{tab:zimpol_injection_results}, the ADI throughput for the extended source, measured within $r_{\mathrm{ap}}$ against the total injected flux, is $\mathcal{T} \approx 8.0\%$ in N\_H$\alpha$ and $\approx 8.9\%$ in Cnt\_H$\alpha$. The aperture encloses $\approx 20$--$21\%$ of the unattenuated template, so ADI attenuates the source by a factor of $\simeq 2.5$. The attenuation arises from self-subtraction of the extended source under the small field rotation ($28\fdg1$).

\begin{figure*}[t]
    \centering
    \includegraphics[height=0.82\textheight,keepaspectratio]{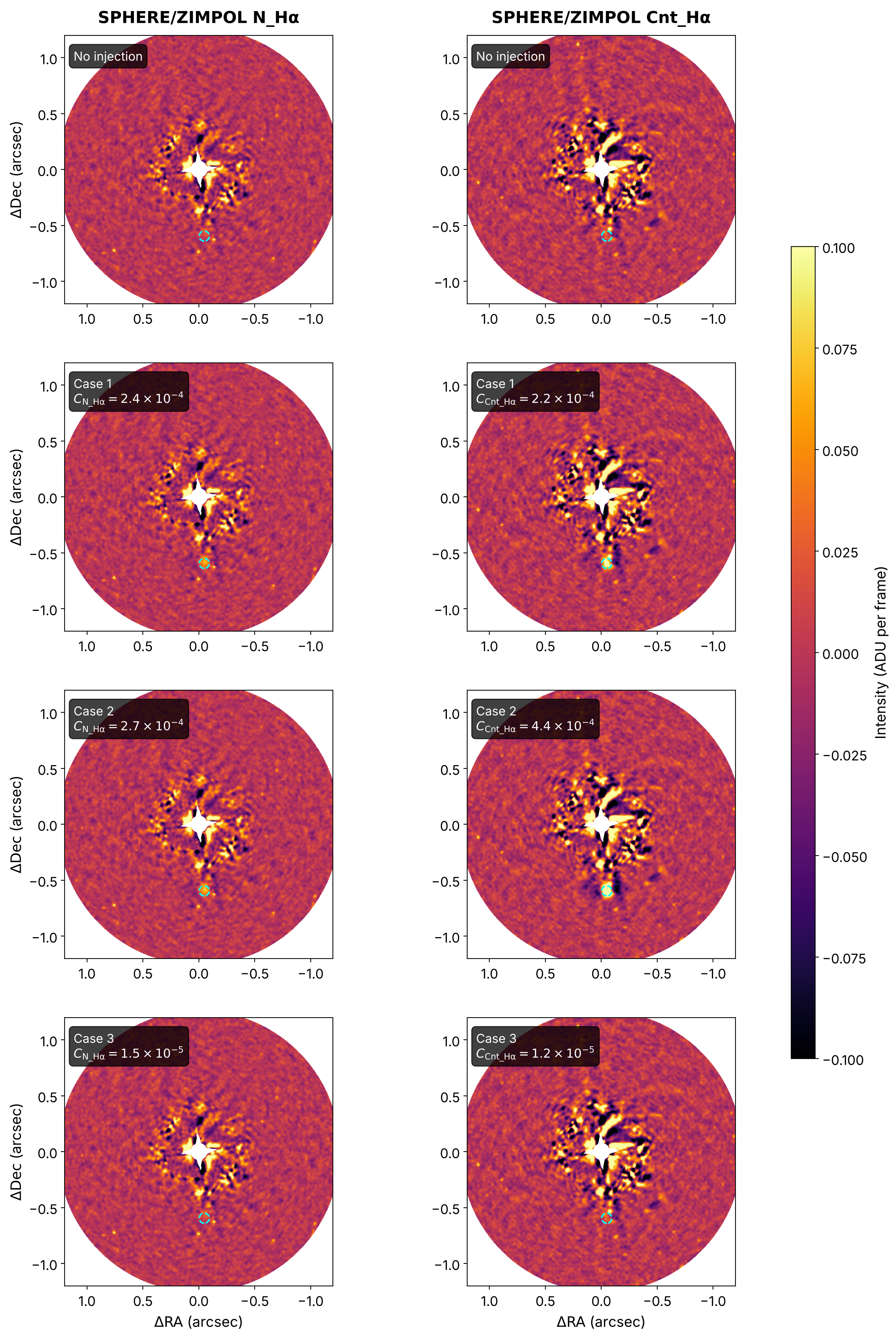}
    \caption{Comparison of forward modeling of AB~Aur~b with the ZIMPOL data set at KL=5. (Left column) SPHERE/ZIMPOL N\_H$\alpha$. (Right column) SPHERE/ZIMPOL Cnt\_H$\alpha$. (Row~1) No injection. (Rows~2--4) Cases~1--3, with the injected contrasts listed in Table~\ref{tab:zimpol_injection_results}. In all panels, the cyan dashed circle indicates the location and spatial extent ($r_{\mathrm{ap}} = 45$\,mas) of AB~Aur~b ($r = 0\farcs597, \mathrm{PA} = 184\fdg7$). All images are smoothed with a Gaussian of $\sigma = 2.5$~pix and displayed on an identical linear color scale in ADU per frame, with North up and East to the left.}
    \label{fig:zimpol_injection_full}
\end{figure*}

Figure~\ref{fig:zimpol_injection_full} compares the original science data (Row~1) with the three injection cases (Rows~2--4).

\section{Ridge Extraction and Spiral Model Diagnostics}
\label{sec:diagnostics_appendix}

\subsection{Morphological Framework and Ridge Extraction}
\label{sec:ridge_extraction_appendix}

We traced the features in two steps. A finite-width ribbon analysis, run on $Q_\phi$ and $U_\phi$ maps smoothed with a Gaussian of $\sigma = 1.5$\,pix, assessed azimuthally continuous connectivity, peak prominence, and consistency with the $U_\phi$ null test. The ribbon analysis traced $f_1$ over $r = 0\farcs115$--$0\farcs223$, confirmed the bridge as a broad connection, and found continuous connectivity in an inner portion ($r = 0\farcs151$--$0\farcs208$) of $S_2$. The geometry was then measured with a direct fit to the images for $f_1$ (Appendix~\ref{sec:spiral_fitting_appendix}) and from a one-dimensional ridge for $S_2$ and the bridge.

The ridges of $S_2$ and the bridge were extracted within guided search corridors, because unguided centroiding is biased by the bright inner emission at $r < 0\farcs114$ and diverges beyond $r = 0\farcs20$, where the steep $r^{-2}$ illumination drop and residual noise dominate. The ridge is the position angle of the highest $Q_\phi$ at each radius, sampled every $5$\,mas, and was determined by one-dimensional subpixel parabolic fits without local pitch or curvature constraints. We traced it in H$\alpha$ on a map smoothed with a Gaussian of $\sigma = 1.5$\,pix, which broadens the PSF to $29$\,mas, still narrower than $S_2$ and the bridge (FWHM of $\approx 65$ and $47$\,mas). For $f_1$, whose outer leg is faint, we instead measured the center of the arm at each radius (Figure~\ref{fig:vamp_pdi_spirals}) by fitting the model of Appendix~\ref{sec:spiral_fitting_appendix} to that radius alone, in both filters together and with the fitted width, on maps smoothed in the same way. We did not weight the map by $r^2$ to compensate for the illumination falloff, because a factor that depends only on radius does not change these positions. Along the three features the median $|U_\phi|/Q_\phi$ in H$\alpha$ is $0.22$.

We use two measures of significance. The per-pixel SNR of a point on a feature is its $Q_\phi$ over $1.4826$ times the median absolute deviation of $Q_\phi$ in the annulus at the same radius, without background subtraction. The combined significance of a feature, quoted in Section~\ref{sec:pdi_results} and Table~\ref{tab:spiral_fit_parameters_compact}, was formed by binning its trace into $N_{\rm indep} = \mathrm{round}(L_{\rm arc}/\theta_{\rm res})$ equal arc-length bins, where $L_{\rm arc}$ is the length of the fitted curve and $\theta_{\rm res} = \lambda/D = 16.5$\,mas ($N_{\rm indep} = 12$, $15$ and $8$ for $f_1$, $S_2$ and the bridge), and evaluating $\sum_b S_b / ( \sum_b \sigma_b^2 )^{1/2}$ over the bins, where $S_b$ and $\sigma_b$ are the mean ridge brightness and the mean annular noise in each bin.

At $r = 0\farcs15$ the azimuthal maximum of $Q_\phi$ falls on $f_1$ (${\rm PA} = 200^\circ$--$220^\circ$) in both filters. The arm centers follow the fitted spiral to within $4$\,mas. The outermost $f_1$ emission is faint and may still include overlapping dust streamers or illumination edges.

\subsection{Spiral Model Fitting and Model Comparison}
\label{sec:spiral_fitting_appendix}

For $f_1$ we fitted the $Q_\phi$ images directly. At every radius between $0\farcs130$ and $0\farcs268$, in steps of a quarter of a pixel, the brightness over ${\rm PA} = 150^\circ$--$245^\circ$ was modeled as the sum of a constant, a linear gradient in position angle and a Gaussian arm, whose amplitudes are free at each radius and in each filter. All radii and both filters share the geometry, a broken logarithmic spiral on which the Gaussian is centered at each radius, with the node ($r_{\rm kink}$, ${\rm PA}_{\rm kink}$), the pitch angles $\psi_{\rm in}$ and $\psi_{\rm out}$ and the width of the arm perpendicular to the spiral ($\sigma = 27$\,mas in the best fit) as free parameters. The data were weighted by the inverse variance estimated from the scatter of the $35$ polarimetric cycles. We did not use smaller radii, where the bright inner disk affects the apparent position of the arm.

The uncertainties are the rms deviations from the input parameters when an arm with the fitted geometry, brightness and width is inserted at $20$ other position angles, more than $40^\circ$ from the observed features, and fitted in the same way. The change of pitch angle at the node is $28^\circ$. It is $6.4$ times its random error, measured by resampling the polarimetric cycles, and is found in each filter alone ($29^\circ$, $4.7$ and $4.9$ times the random error in H$\alpha$ and H$\alpha$\_cont). A single logarithmic spiral ($\psi_{\rm sky} \approx 53^\circ$) increases $\chi^2$ by $107$, while for unbroken arms inserted at the same position angles the increase is at most $19$. A fit to a ridge of $f_1$ extracted as for $S_2$ and the bridge gives consistent pitch angles.

The ridges of $S_2$ and the bridge were fitted with a single logarithmic spiral ($\theta(r) = a_0 + b_0 \ln r$), with position angle as the dependent variable, which is the better-conditioned choice for the near-radial bridge. Direct fits to the images of both filters, as for $f_1$, give consistent pitch angles. The uncertainties were measured with inserted arms, as for $f_1$.

Following \citet{Boccaletti2026}, we repeated the $f_1$ fit in the disk plane for ${\rm PA}_{\rm disk,maj} \in \{55^\circ, 60^\circ\}$ and $i \in \{20^\circ, 25^\circ, 30^\circ\}$, which span the literature ranges \citep{Tang2012, Tang2017}. The inner branch is insensitive to this choice ($\psi_{\rm in,disk} = 66^\circ$--$67^\circ$), while the outer branch, which lies closer to the disk minor axis, spans $\psi_{\rm out,disk} = 40^\circ$--$43^\circ$.
Across the six combinations $r_{\rm kink,disk}$ spans $29.1$--$30.2$\,au.

\bibliography{library}                                    
\end{document}